\documentclass[10pt,prd,preprintnumbers,floatfix,aps,nofootinbib,showpacs,twocolumn,superscriptaddress,noshowpacs]{revtex4-2}
\usepackage{amsmath}
\IfFileExists{bbm.sty}%
  {\usepackage{amssymb}\usepackage{bbm}\def\dblfont{\mathbbm}}%
  {\usepackage{unicode-math}\def\dblfont{\mathbb}}
\newcommand{\dbl}[1]{\dblfont{#1}}
\ifdefined\square\else\def\square{\mdlgwhtsquare}\fi
\usepackage{xcolor}

\makeatletter
\@ifclassloaded{revtex4-2}{}{%
  }
\makeatother

\newcommand{\fpr}{\varphi}               % symbol for f'(F): change here
\newcommand{\calF}{\mathcal{F}}
\newcommand{\calG}{\mathcal{G}}
\newcommand{\ff}{\mathfrak{f}}           % complex field-strength amplitude
\newcommand{\bb}{\dbl{b}}                % scalar amplitude of the radial wave
\newcommand{\kk}{\dbl{k}}                % wavenumber of the radial wave
\newcommand{\Fav}{\langle\calF\rangle}
\newcommand{\Ftt}{\calF_{2\theta}}
\newcommand{\zav}{\langle\fpr\rangle}
\newcommand{\ztt}{\fpr_{2\theta}}
\newcommand{\nd}{\mathrm{eff}}           % label of dimensionless (effective) couplings
\newcommand{\xind}[1]{\xi_{#1,\nd}}
\newcommand{\nlp}{\beta}                 % nonlinearity parameter
\newcommand{\Ncal}{\mathcal{N}}          % conserved wave action
\newcommand{\hp}{h'}                     % homogeneous first-order polarization
\newcommand{\Kcal}{\mathcal{K}}
\newcommand{\Ec}{E_{\rm c}}
\newcommand{\order}{\mathcal{O}}
\newcommand{\re}{\operatorname{Re}}
\newcommand{\im}{\operatorname{Im}}
\newcommand{\EE}{\dbl{E}}                % ensemble average

\newcommand{\be}{\begin{equation}}
\newcommand{\ee}{\end{equation}}
\newcommand{\ba}{\begin{eqnarray}}
\newcommand{\ea}{\end{eqnarray}}
\newcommand{\nn}{\nonumber}

\newcommand{\Gcal}{\mathcal{G}}
\newcommand{\etaD}{\eta_{\rm duality}}
\newcommand{\aEM}{\alpha_{\rm EM}}

\begin{document}
\preprint{IFT-UAM/CSIC-26-178, YITP-26-178}

\title{Does nonlinear electrodynamics violate cosmic distance duality?}

\author{Gustavo Gancedo Crespo}
\email{gustavo.gancedo@estudiante.uam.es}
\affiliation{Instituto de F\'isica Te\'orica UAM-CSIC, Universidad Auton\'oma de Madrid, Cantoblanco, 28049 Madrid, Spain}

\author{Rub\'{e}n Arjona}
\email{ruben.arjona@universidadeuropea.es}
\affiliation{Universidad Europea de Madrid, Campus de Villaviciosa, Calle Tajo s/n,  
28670, Villaviciosa de Od\'{o}n, Madrid, Spain}

\author{Antonio De Felice}
\email{antonio.defelice@yukawa.kyoto-u.ac.jp}
\affiliation{Center for Gravitational Physics and Quantum Information,
Yukawa Institute for Theoretical Physics, Kyoto University, 606-8502, Kyoto, Japan}

\author{Savvas Nesseris}

\email{savvas.nesseris@csic.es}
\affiliation{Instituto de F\'isica Te\'orica UAM-CSIC, Universidad Auton\'oma de Madrid, Cantoblanco, 28049 Madrid, Spain}

\date{\today}

\begin{abstract}
The Etherington relation, also known as the cosmic distance duality relation (DDR), is a fundamental component of the standard cosmological model that relates the luminosity  distance $D_\mathrm{L}(z)$ and the angular diameter distance $D_\mathrm{A}(z)$ via $D_\mathrm{L}(z)=(1+z)^2\, D_\mathrm{A}(z)$, for a source at some redshift $z$, and holds as long as the photon number is conserved, gravity is described by a metric theory and photons travel on null geodesics. Here we demonstrate that within the context of General Relativity, nonlinear electrodynamics (NED), i.e. nonlinear extensions of Maxwell's theory, also satisfy the DDR in the absence of background fields for a broad class of models, contrary to claims made for related couplings. We point out that the perceived apparent violation of the DDR arises only when the Maxwell energy-momentum tensor, as reconstructed by an observer out of the electric and magnetic fields, is used in place of the NED one. Then, we solve the complete field equations to first order in the nonlinearity parameter, which requires the post-geometric invariant, and show that the DDR holds at leading geometric-optics order, at first order in the coupling, and for shear-free ray bundles. Finally, we also consider an outgoing radial wave propagating in an expanding universe and we first confirm explicitly our previous more general analysis, but we also find the specific form of the field invariant $\calF$, i.e. the Maxwell Lagrangian. We find the invariant depends on both the wave polarization and the NED coupling, thus potentially providing further ways to test these theories in the future.
\end{abstract}
\maketitle

{\renewcommand{\thefootnote}{}%
 \footnotetext{Except for the first author, all authors are listed in alphabetical order by surname.}}

% ======================================================================
\section{Introduction}\label{sec:introduction}
% ======================================================================
Data analyses in cosmology typically rest on a number of explicit or underlying assumptions. Among the most common are: adherence to the Copernican principle (implying that our location in the Universe is not special), conservation of photon number, and large-scale homogeneity and isotropy of the cosmos. These assumptions form the conceptual foundation of the standard cosmological model and remain broadly  consistent with current observations, yet they can break down in many theoretical extensions of both cosmology and particle physics, often grouped under the umbrella of beyond the standard model (BSM) physics.

Here, we turn our attention to another key assumption, distinct in nature but closely related to the above, which is the distance duality relation (DDR), also known as the Etherington relation \cite{Etherington1933}. This relation underpins many cosmological probes by connecting luminosity and angular
diameter distances, and it also determines the expected redshift evolution of the cosmic microwave background (CMB) temperature. The DDR is explicitly described by \cite{Etherington1933} 
\be
D_\mathrm{L}(z)=(1+z)^2 D_\mathrm{A}(z),\label{eq:DDR}
\ee
assuming that the photons travel on null geodesics and that their number is conserved, where $D_\mathrm{L}(z)$ and $D_\mathrm{A}(z)$ are the luminosity and angular diameter distances of a source respectively, evaluated at a redshift $z$.

More specifically, following the geometric-optics formulation developed by Sachs and Ellis \cite{Sachs1961,Ellis1971,Ellis2007}, for the Etherington relation to hold three conditions must be simultaneously satisfied:
\begin{itemize}
    \item The space-time is described by a metric theory of gravity,
    \item Photons travel along null geodesics,
    \item Photon number is conserved.
\end{itemize}
The first two conditions are related to the nature of space-time while the third condition corresponds normally to astrophysical mechanisms or particle physics~\cite{Liao:2019xug}. Specifically, in classical field theory, the third condition is the conservation of the energy current of the radiation along the bundle; for Maxwell fields in geometric optics it coincides with the conservation of the wave action, i.e. of the photon number, but for nonlinear theories the two notions must be distinguished, and it is the former that enters the observed flux.

Thus, if any of the aforementioned assumptions is violated, then the DDR is also violated. In this case then, observational tests of the DDR can serve as a powerful means of assessing the validity of entire families of modified gravity and non-standard physics models.

One way to parametrize deviations from the DDR is by introducing the duality parameter $\etaD(z)$ and the exponent $\epsilon(z)$ such that
\ba
\etaD(z)&\equiv&\frac{D_\mathrm{L}(z)}{(1+z)^2\, D_\mathrm{A}(z)} \nn \\
&=&(1+z)^{\epsilon(z)},\label{eq:etaD_def}
\ea
which is equal to unity when the assumptions hold, i.e.\ $\etaD(z)=1$ and $\epsilon(z)=0$. The exponent $\epsilon(z)$ should not be confused with the geometric-optics expansion parameter $\epsilon$ introduced in Sec.~\ref{sec:go}; the meaning will always be clear from the context, as the former always carries an explicit redshift argument.

Then, the Etherington relation can act as a null test and cross-calibration for combining heterogeneous surveys, because it ties standard candle luminosity distances to standard ruler angular distances without assuming a specific dark energy or modified gravity model. Thus, the DDR was quickly identified as a probe of exotic physics and of cosmic opacity~\cite{Bassett:2003vu,Uzan:2004my}. By combining supernova observations with expansion rate measurements, previous studies have constrained possible departures from the standard DDR to be at the level of a few percent \cite{Avgoustidis:2010ju,Ma:2016bjt}.

The recent baryon acoustic oscillation measurements of DESI DR2~\cite{DESI:2025zgx} have prompted renewed tests in combination with supernova compilations, with some analyses reporting a redshift-dependent inconsistency~\cite{Afroz:2025iwo} and others finding agreement with the DDR~\cite{Dinda:2025hiu,Das:2026hfp}, which makes a clear theoretical understanding of which physical effects can, and cannot, violate it particularly timely.

There have also been forecasts for Stage-IV surveys, such as Euclid, that explicitly include constraints on $\etaD(z)$, quantifying how combined imaging, spectroscopy, and external probes can detect or rule out deviations from unity at the percent level \cite{Martinelli:2020hud}. Recent constraints give $\epsilon \approx 0.013 \pm 0.029$, consistent with zero, and similar results hold when the deviation is allowed to vary in redshift bins, indicating no statistically significant violation of $\etaD = 1$. If one combines upcoming Euclid and external data products (e.g.\ DESI and SnIa), these constraints could tighten by a factor of $\sim 6$ in both parametric and non-parametric reconstructions \cite{Martinelli:2020hud}. 

In the context of surveys such as DESI and Euclid these null tests are integrated in the analysis pipeline, as before combining Supernova Type Ia (SnIa) and Baryon Acoustic Oscillation (BAO) data, one should reconstruct $\etaD(z)$ and check for tensions or redshift trends that could bias the inferred parameters \cite{Keil:2025ysb}.

On the theory side, several classes of models and mechanisms have been proposed that could, in principle, lead to violations of the DDR by breaking one or more of its underpinning assumptions. A canonical example is photon-axion (or axion-like particle) mixing which occurs when photons travelling through cosmic magnetic fields convert partially into axions (or vice versa), resulting in an apparent loss (or gain) of photons and hence a deviation of $\etaD(z)$ from unity \cite{Buen-Abad:2020zbd, Tiwari:2016cps}. Another way of violating the DDR is through a nonminimal coupling of matter to gravity, as in theories where the matter Lagrangian couples nontrivially to curvature, the reciprocity relation can break down \cite{Azevedo:2021npm, Carloni:2016glo}. Finally, the DDR can also be violated in modified gravity or exotic photon propagation scenarios where photons do not strictly follow null geodesics \cite{HeesMinazzoli2014, Bohmer:2018kfn}.

Photon–ALP, where ALP stands for axion-like particles, conversion in an external magnetic field is a distinct mechanism for an apparent departure from distance duality. The transverse field couples the photon and ALP perturbations already in the classical linearized wave equations. If only photons are emitted, and conversion leaves the ray geometry and redshift unchanged, the observed photon flux is multiplied by the survival probability $P_{\gamma\gamma}$. The inferred luminosity distance then increases by $P_{\gamma\gamma}^{-1/2}$, while the angular-diameter distance is unchanged. This is a loss of flux from the detectable photon sector, not an artefact of evaluating the electromagnetic flux with the Maxwell stress tensor instead of the full nonlinear one. Our calculation has neither an independent electromagnetic background nor a propagating ALP channel.

Here we focus on nonlinear electrodynamics, which has a long history starting with Born and Infeld who proposed their theory in order to obtain a finite self-energy of the point charge~\cite{Born:1934gh}, while Euler, Kockel, Heisenberg and Weisskopf showed that vacuum polarization in QED generates nonlinear corrections to the Maxwell Lagrangian~\cite{Euler:1935zz,Heisenberg:1936nmg,Weisskopf:1936hya}, later obtained to all orders in a constant field by Schwinger~\cite{Schwinger:1951nm}. More general Lagrangians of other invariants were further systematically studied by Pleba\'nski~\cite{Plebanski:1970zz}. Interest was renewed when the Born--Infeld action was found to describe gauge fields on D-branes~\cite{Fradkin:1985qd}, and NED has since been studied for its duality and conformal properties~\cite{Gibbons:1995cv,Bandos:2020jsw,Sorokin:2021tge}, as a source of regular black holes~\cite{Ayon-Beato:1998hmi,DeFelice:2024seu} and in cosmology~\cite{DeLorenci:2002mi,Novello:2003kh}.

Experimentally, light-by-light scattering has been observed in ultraperipheral heavy-ion collisions at the LHC~\cite{ATLAS:2017fur}, bounding the Born--Infeld scale at $M_{\rm BI}\gtrsim100$~GeV~\cite{Ellis:2017edi}, while vacuum magnetic birefringence is searched for in the laboratory~\cite{Ejlli:2020yhk} and in the polarization of radiation from neutron stars~\cite{Mignani:2016fwz,Taverna:2022jgl}. In external fields, small-amplitude waves propagate along the null cones of an effective metric and are in general birefringent~\cite{Bialynicka-Birula:1970nlh,Adler:1971wn,Dittrich:1998fy,Novello:1999pg,Obukhov:2002xa}, so that the assumption that light follows null geodesics of the spacetime metric is not automatic in NED.

A single plane wave, on the other hand, is a null field and solves every NED exactly as for a freely propagating wave, nonlinear effects arise only from departures from the plane-wave form, as in the generation of harmonics by focused laser beams~\cite{Fedotov:2006ii,Marklund:2006my}. In this work we compute these effects for a curved wavefront in geometric optics and determine their consequences for the DDR. For simplicity we restrict to Lagrangians $f(\calF)$; the dependence on other invariants, required for duality-invariant theories such as the full Born--Infeld Lagrangian or ModMax and present in the Euler--Heisenberg Lagrangian, is left for future work.

Such couplings also induce a variation of the fine-structure constant~\cite{Bekenstein:1982eu,Sandvik:2001rv,Uzan:2024ded,Vacher:2022sro}, a connection we develop in a companion paper (in preparation). Note that More et al.\ showed that the DDR survives in the most general linear electrodynamics without birefringence, which includes dilaton and axion couplings~\cite{More:2016fca}. The case of NED is different in an essential way: the coefficient of the Maxwell term is not an external field but is fixed by the invariant of the radiation itself.

These two topics are closely connected as in both Bekenstein-type theories and nonlinear electrodynamics (NED), such as the Euler--Heisenberg effective
Lagrangian of QED \cite{Heisenberg:1936nmg,Dunne:2004nc} or Born--Infeld electrodynamics \cite{BeltranJimenez:2021oaq}, the photon kinetic term is multiplied by a field-dependent coefficient $\varphi$. The leading geometric-optics amplitude then obeys a transport equation that is not of the standard conservation form, and it has been argued \cite{Sotiriou:2008it,Minazzoli2013,HeesMinazzoli2014,MinazzoliHees2014,Holanda2016,Holanda2017} that this implies a modified photon number and hence $\etaD(z)=\sqrt{\varphi(z=0)/\varphi(z)}$, making the duality parameter a direct probe of the variation of $\aEM$. Alternative formulations employing rescaled fields suggested instead that photon number and black-body redshifting remain standard \cite{BarrowMagueijo2014}, and it was emphasized in Ref.~\cite{HeesObservables2015} that field redefinitions can shift the explicit dependence on $\varphi$ between the kinetic term and the matter coupling.

In this work we revisit this problem for NED, starting from the complete field--matter system in the absence of background fields. We first identify the flux delivered to an absorbing detector, which is the energy current of the full NED energy--momentum tensor. We then solve the complete field equation in geometric optics, to first post-geometric order and first order in the nonlinearity. Since $\calF$ is quadratic in the field, $f'(\calF)$ oscillates at twice the frequency of the wave, and we give its harmonics in closed form for any $f$ describing regular local models with a Maxwell limit, and a hierarchy justifying the leading quadratic correction. The beat between the $2\theta$ harmonic of $f'(\calF)$ and the negative-frequency part of the real field adds a term to the transport equation of the amplitude and a correlation term to the averaged energy--momentum tensor; neither is captured if $f'(\calF)$ is replaced by its average.

We show that the field equations projected onto the fundamental harmonic is precisely the condition for the averaged NED energy--momentum tensor to be conserved. For an isotropically expanding bundle the rays remain null geodesics, the flux dilutes with the area of the bundle, and $\etaD=1$ for any $f$, without assuming a Friedmann--Lema\^itre--Robertson--Walker (FLRW) symmetry; the result extends to the bolometric flux of a spectrum.

For sheared bundles the wave induces a birefringence, which we do not consider in this work. The apparent violation of the DDR arises only if the Maxwell energy--momentum tensor, as reconstructed by an observer from the measured fields, or the average of $f'(\calF)$ is used in place of the full NED tensor. Finally, for an outgoing radial wave in FLRW we compute the invariant explicitly, finding that it is a near-zone effect that depends on the polarization of the radiation, compute the equation of state of the beam, and express our results in terms of Stokes parameters for coherent, randomly polarized and chaotic radiation.

Our paper is structured as follows: in Sec.~\ref{sec:ned} we present the NED action and its coupling to charged matter, the NED and Maxwell energy--momentum tensors, the definition of the observed energy flux, and the cosmological background. In Sec.~\ref{sec:go} we set up geometric optics with the complete field equation: we derive the harmonic content of $\calF$ and of $f'(\calF)$, project the field equation onto the fundamental harmonic, establish the power counting, and solve the amplitude equations at zeroth and first order in the nonlinearity. In Sec.~\ref{sec:flux} we compute the cycle-averaged energy--momentum tensor and the flux and show that the DDR holds. In Sec.~\ref{sec:radial} we apply the formalism to an outgoing radial wave in FLRW, computing the invariant, the first-order amplitude, the flux and luminosity distance, and the trace of the energy--momentum tensor. In Sec.~\ref{sec:avg} we express the results in terms of Stokes parameters and discuss ensemble and spectral averages. We conclude in Sec.~\ref{sec:conclusions}, while appendices~\ref{app:A} and~\ref{app:B} contain the derivation of the harmonics of $\calF$ and of the transport law for the area of the bundle.
% ======================================================================
\section{nonlinear electrodynamics}\label{sec:ned}
% ======================================================================

\subsection{Action and field equations}

We consider nonlinear electrodynamics (NED) in $3+1$ dimensions, minimally coupled to gravity, described by the Einstein-Hilbert action, and to charged matter,
\begin{equation}
S=\int d^4x\,\sqrt{-g}\left[\frac12 M_{\rm Pl}^2R+f(\calF)+\mathcal L_\mathrm{m}\right],
\label{eq:action}
\end{equation}
with $\hbar=c=1$, signature $(-,+,+,+)$, $M_{\rm Pl}^2=(8\pi G_\mathrm{N})^{-1}$ and
\begin{equation}\label{eq:def_Fmunu_and_calF}
F_{\mu\nu}=2\nabla_{[\mu}A_{\nu]},\qquad \calF=-\frac14F_{\mu\nu}F^{\mu\nu}=\frac12\left(E^2-B^2\right),
\end{equation}
where $M_{[\mu\nu]}\equiv\frac12(M_{\mu\nu}-M_{\nu\mu})$, and $\boldsymbol E$, $\boldsymbol B$ are the electric and magnetic field respectively. The function $f$ is real, and $\mathcal L_\mathrm{m}$ contains all the other fields of the standard model. For simplicity, we restrict our NED Lagrangian to functions of $\calF$ alone and not of the other invariant constructed with the dual stress tensor as $\Gcal\equiv-\frac14F_{\mu\nu}\tilde F^{\mu\nu}=\boldsymbol E\cdot\boldsymbol B$, where $\tilde F^{\mu\nu}=\frac12 \epsilon^{\mu\nu\rho\sigma}\,F_{\rho\sigma}$ is the dual electromagnetic tensor. Throughout we use the compact notation
\begin{equation}
\fpr\equiv f'(\calF)=\frac{df}{d\calF},
\label{eq:zetadef}
\end{equation}
which is the coefficient of the Maxwell term and equals one in Maxwell theory. Varying Eq.~\eqref{eq:action} with respect to $A_\mu$ gives, together with the Bianchi identity,
\begin{equation}
\nabla_\mu\left(\fpr F^{\mu\nu}\right)=J^\nu,\qquad \nabla_{[\lambda}F_{\mu\nu]}=0,
\label{eq:fieldeq}
\end{equation}
where $J^\nu$ is the electric current defined in Sec.~\ref{sec:matter}. The coefficient $\fpr$ is not an independent field: it is fixed algebraically by the local value of the invariant of the field itself, which makes Eq.~\eqref{eq:fieldeq} nonlinear.

In the weak-field regime we may expand the Lagrangian as
\begin{equation}
f(\calF)=\calF+\sum_{n\ge2}\xi_n\calF^n,\qquad \xi\equiv\xi_2=\frac12f''(0),
\label{eq:fexp}
\end{equation}
where $\xi_n$ has dimensions of mass$^{-4(n-1)}$. Although we keep the couplings $\xi_n$ undetermined, to treat a general model, we use two examples to illustrate their values in realistic theories. The Euler--Heisenberg effective Lagrangian of QED~\cite{Heisenberg:1936nmg,Dunne:2004nc} is, in Heaviside--Lorentz units, $\calF+\frac{2\alpha^2}{45m_e^4}(4\calF^2+7\calG^2)+\dots$, so that $\xi=8\alpha^2/(45m_e^4)$ once $\calG$ is neglected. Born--Infeld electrodynamics~\cite{Born:1934gh}, again neglecting $\calG$, has
\begin{equation}
f=M_{\rm BI}^4\left(1-\sqrt{1-\frac{2\calF}{M_{\rm BI}^4}}\right),\quad
\fpr=\left(1-\frac{2\calF}{M_{\rm BI}^4}\right)^{-1/2},
\label{eq:BI}
\end{equation}
and $\xi=1/(2M_{\rm BI}^4)$. We show in Sec.~\ref{sec:counting} that, at the order we work, any $f$ enters only through $\xi$, and we leave the general case including both invariants $\calF$ and $\calG$ for future work.

\subsection{Charged matter, energy--momentum tensors and the energy flux}
\label{sec:matter}

The energy carried by the radiation is measured by absorbing it in matter, so the definition of the flux requires the coupling to charged matter. The charged fields $\psi$ enter $\mathcal L_\mathrm{m}$ through the covariant derivative $D_\mu\psi=(\nabla_\mu+ieA_\mu)\psi$, and the electric current is
\begin{equation}
J^\nu\equiv-\frac{1}{\sqrt{-g}}\frac{\delta(\sqrt{-g}\,\mathcal L_\mathrm{m})}{\delta A_\nu},\qquad \nabla_\nu J^\nu=0,
\label{eq:current}
\end{equation}
where the conservation law follows from the gauge invariance of $S_\mathrm{m}$, consistently with $\nabla_\nu\nabla_\mu(\fpr F^{\mu\nu})=0$.

Varying the action with respect to the metric, $T_{\mu\nu}=-\frac{2}{\sqrt{-g}}\frac{\delta(\sqrt{-g}\mathcal L)}{\delta g^{\mu\nu}}$, and using $\delta\calF/\delta g^{\mu\nu}=-\frac12F_{\mu\alpha}F_\nu{}^\alpha$, we find
\begin{align}
T^{\rm NED}_{\mu\nu}&=\fpr\,F_{\mu\alpha}F_\nu{}^\alpha+g_{\mu\nu}f(\calF)\nonumber\\
&=\fpr\,T^{\rm EM}_{\mu\nu}+g_{\mu\nu}\left[f(\calF)-\fpr\calF\right],
\label{eq:TNED}\\
T^{\rm EM}_{\mu\nu}&=F_{\mu\alpha}F_\nu{}^\alpha+g_{\mu\nu}\calF .
\label{eq:TEM}
\end{align}
where $T^{\rm NED}_{\mu\nu}$ is the tensor that appears in the right-hand-side of the Einstein equations, while  $T^{\rm EM}_{\mu\nu}$ is the Maxwell tensor, i.e.\ what an observer obtains by inserting the measured electric and magnetic fields in the Maxwell expressions. The two tensors differ in their trace,
\begin{gather}
T^{\rm EM}\equiv g^{\mu\nu}T^{\rm EM}_{\mu\nu}=0,\nonumber\\
T^{\rm NED}=4\left[f(\calF)-\fpr\calF\right]=-4\sum_{n\ge2}(n-1)\,\xi_n\calF^n .
\label{eq:trace}
\end{gather}
The tracelessness of $T^{\rm EM}_{\mu\nu}$ holds off shell and is the statement of the conformal invariance of the Maxwell action in four dimensions. Under a Weyl rescaling $g_{\mu\nu}\to e^{2\omega}g_{\mu\nu}$ at fixed $A_\mu$, $\sqrt{-g}\to e^{4\omega}\sqrt{-g}$ and $\calF\to e^{-4\omega}\calF$, so that $\sqrt{-g}\,f(\calF)$ is invariant only if $f$ is linear, and for an infinitesimal rescaling the variation of the electromagnetic action is
\begin{equation}
\delta S_{\rm NED}=\int d^4x\sqrt{-g}\,T^{\rm NED}\,\delta\omega .
\end{equation}
The trace therefore measures the breaking of conformal invariance by the nonlinearity. For radiation it also measures the departure from the equation of state $w=1/3$. Defining, for an observer $u^\mu$, $\rho=T_{\mu\nu}u^\mu u^\nu$ and $P=\frac13h^{\mu\nu}T_{\mu\nu}$, with $h^{\mu\nu}=g^{\mu\nu}+u^\mu u^\nu$, one has $T=-\rho+3P$, and Eq.~\eqref{eq:TNED} gives
\begin{gather}
\rho^{\rm NED}=\fpr\rho^{\rm EM}-\left(f-\fpr\calF\right),\nonumber\\ P^{\rm NED}=\fpr P^{\rm EM}+\left(f-\fpr\calF\right),\nonumber\\
w\equiv\frac P\rho=\frac13+\frac{T}{3\rho}.
\label{eq:eos}
\end{gather}
The Maxwell tensor always gives $w=1/3$, whereas for NED the correction is set by $f-\fpr\calF$, which for the quadratic model is $-\xi\calF^2$: then $T^{\rm NED}=-4\xi\calF^2$, and $w<1/3$ for $\xi>0$, as for Euler--Heisenberg and Born--Infeld. The size of this effect for the radial wave is computed in Sec.~\ref{sec:radial}.

Using only the Bianchi identity one finds, for any field configuration,
\begin{equation}
\nabla_\mu T^{\mu\nu}_{\rm NED}=F^\nu{}_\alpha\,\nabla_\mu\!\left(\fpr F^{\mu\alpha}\right),
\label{eq:divT}
\end{equation}
and, on shell,
\begin{equation}
\nabla_\mu T^{\mu\nu}_{\rm NED}=-f^\nu_m,\qquad \nabla_\mu T^{\mu\nu}_m=f^\nu_m,\qquad f^\nu_m\equiv J_\lambda F^{\lambda\nu},
\label{eq:conservation}
\end{equation}
where the second equation follows from the diffeomorphism invariance of the total action. The four-force density $f^\nu_m$ transfers energy and momentum between the field and the charged matter; an observer with four-velocity $u^\mu$ measures the power $P=-u_\nu f^\nu_m$ per unit proper volume delivered to matter. The Maxwell tensor instead satisfies
\begin{equation}
\nabla_\mu T^{\mu\nu}_{\rm EM}=-\frac1\fpr\left[f^\nu_m+\left(T^{\mu\nu}_{\rm EM}-g^{\mu\nu}\calF\right)\nabla_\mu\fpr\right].
\label{eq:divTEM}
\end{equation}
It exchanges energy with matter at the rate $f^\nu_m/\fpr$ rather than $f^\nu_m$, and even in vacuum it is not conserved wherever $\fpr$ varies.

Consider now an absorbing detector at rest with respect to $u^\mu$, with $u^\mu$ approximately constant across it. Integrating $P$ over the detector and over a time much longer than the period of the radiation, and using Eq.~\eqref{eq:conservation} and Gauss' theorem, the absorbed power equals the energy current of $T^{\rm NED}_{\mu\nu}$ entering the detector, since the energy stored in the field inside the detector does not grow in a steady state. For a surface element with unit normal $n^\mu$, $n_\mu u^\mu=0$, oriented along the propagation direction, the energy flux is therefore
\begin{equation}
F_0[T_{\mu\nu}]\equiv-\left\langle T_{\mu\nu}\right\rangle u^\mu n^\nu,
\label{eq:fluxdef}
\end{equation}
evaluated with $T^{\rm NED}_{\mu\nu}$, where $\langle\,\cdot\,\rangle$ denotes the average over a cycle defined in Sec.~\ref{sec:harmonics}. Because $u^\mu n^\nu g_{\mu\nu}=0$, $F_0[T^{\rm NED}]=F_0[\fpr T^{\rm EM}]$. The flux built from the Maxwell tensor, $F_0[T^{\rm EM}]$, is the energy current of a non-conserved quantity and is not the energy delivered to the detector; the same holds for $\langle\fpr\rangle F_0[T^{\rm EM}]$, because in general $\langle\fpr T^{\rm EM}_{\mu\nu}\rangle\neq\langle\fpr\rangle\langle T^{\rm EM}_{\mu\nu}\rangle$ (Sec.~\ref{sec:flux}).

\subsection{Cosmological background}
\label{sec:FLRW}

We consider a spatially flat Friedmann--Lema\^itre--Robertson--Walker (FLRW) universe in conformal coordinates,
\begin{equation}
ds^2=a^2(\eta)\left[-d\eta^2+dr^2+r^2\left(d\vartheta^2+\sin^2\vartheta\,d\phi^2\right)\right],
\label{eq:FLRW}
\end{equation}
with $H\equiv a^{-1}da/d\eta$. We reserve $\vartheta$ for the polar angle, since $\theta$ denotes the phase of the wave. Because $F^{\mu\nu}$ is antisymmetric, $\nabla_\mu(\fpr F^{\mu\nu})=(-g)^{-1/2}\partial_\mu(\sqrt{-g}\,\fpr F^{\mu\nu})$, and in four dimensions $\sqrt{-g}F^{\mu\nu}=\sqrt{-\bar g}\,\bar F^{\mu\nu}$, where indices of $\bar F^{\mu\nu}$ are raised with the flat metric $\bar g_{\mu\nu}=a^{-2}g_{\mu\nu}$. The vacuum field equation is therefore equivalent to
\begin{equation}
\partial_\mu\left(\sqrt{-\bar g}\,\fpr\,\bar F^{\mu\nu}\right)=0 .
\label{eq:confeq}
\end{equation}
This is flat-space electrodynamics in a medium of permittivity $\fpr$, and the scale factor enters only through the invariant,
\begin{gather}
\calF=a^{-4}\bar{\calF},\qquad \bar{\calF}\equiv-\frac14\bar g^{\mu\alpha}\bar g^{\nu\beta}F_{\mu\nu}F_{\alpha\beta},\nonumber\\
\fpr=f'\!\left(a^{-4}\bar{\calF}\right),
\label{eq:Fconf}
\end{gather}
so that the permittivity depends both on the field and on the scale factor. The conformal invariance of Maxwell theory, Eq.~\eqref{eq:trace}, is lost: Maxwell solutions in Minkowski space carry over to FLRW unchanged, whereas NED solutions do not.

In terms of the electric and magnetic fields measured by an observer $u^\mu$, $E^\mu=F^{\mu\nu}u_\nu$ and $B^\mu=\frac12\epsilon^{\mu\nu\alpha\beta}u_\nu F_{\alpha\beta}$,
\begin{equation}
\calF=\frac12\left(E^2-B^2\right),\qquad E^2=u_{\rm EM}+\calF,\quad B^2=u_{\rm EM}-\calF,
\label{eq:EB}
\end{equation}
with $u_{\rm EM}=T^{\rm EM}_{\mu\nu}u^\mu u^\nu=\frac12(E^2+B^2)$. Unlike $u_{\rm EM}$, $\calF$ is the same for all observers and measures the imbalance between electric and magnetic energy. Plane waves have $\calF=0$, and any departure from a plane wave generically gives $\calF\neq0$.

% ======================================================================
\section{Geometric optics with the nonlinear field equation}\label{sec:go} 
% ======================================================================

\subsection{Eikonal ansatz}
\label{sec:ansatz}

We consider high-frequency radiation in vacuum, $J^\mu=0$, whose reduced wavelength $\bar\lambda$ is much smaller than the scale $L$ over which its amplitude, its polarization and the background vary, and introduce the bookkeeping parameter $\varepsilon\sim\bar\lambda/L$. Following Ref.~\cite{MTW:1973}, we write
\begin{equation}
A_\mu=\re\left\{\left(b_\mu+\varepsilon c_\mu+\varepsilon^2d_\mu+\dots\right)e^{i\theta/\varepsilon}\right\}\equiv\re\left\{a_\mu e^{i\theta/\varepsilon}\right\},
\label{eq:ansatz}
\end{equation}
where $\theta$ is a real phase with wave vector $k_\mu=\nabla_\mu\theta$, so that $\nabla_\mu k_\nu=\nabla_\nu k_\mu$, $b_\mu$ is the geometric-optics amplitude and $c_\mu$, $d_\mu$ are the post-geometric corrections, all complex. We use the Lorenz gauge $\nabla_\mu A^\mu=0$, which holds exactly as $k_\mu a^\mu=i\varepsilon\nabla_\mu a^\mu$, i.e.
\begin{equation}
k_\mu b^\mu=0,\qquad k_\mu c^\mu=i\nabla_\mu b^\mu,\qquad k_\mu d^\mu=i\nabla_\mu c^\mu.
\label{eq:lorenz}
\end{equation}
The field strength is 
\begin{align}
F_{\mu\nu}&=\re\{\ff_{\mu\nu}e^{i\theta/\varepsilon}\}\nonumber\\
\ff_{\mu\nu}&=\frac{2i}{\varepsilon}k_{[\mu}a_{\nu]}+2\nabla_{[\mu}a_{\nu]}\nonumber\\
&=\frac1\varepsilon\,\ff^{(-1)}_{\mu\nu}+\ff^{(0)}_{\mu\nu}+\varepsilon\,\ff^{(1)}_{\mu\nu}+\dots,
\label{eq:fexpansion}
\end{align}
\begin{align}
\ff^{(-1)}_{\mu\nu}&=2ik_{[\mu}b_{\nu]},\qquad
\ff^{(0)}_{\mu\nu}=2ik_{[\mu}c_{\nu]}+2\nabla_{[\mu}b_{\nu]},\nonumber\\
\ff^{(1)}_{\mu\nu}&=2ik_{[\mu}d_{\nu]}+2\nabla_{[\mu}c_{\nu]}.
\label{eq:forders}
\end{align}
Each derivative acting on the phase brings a factor $\varepsilon^{-1}$, while derivatives acting on the amplitudes do not, so a given power of $\varepsilon$ in any expression containing derivatives receives contributions from amplitudes of different orders: $\ff^{(0)}$ contains both $c_\mu$ and the derivative of $b_\mu$, and in quadratic quantities the product $\ff^{(-1)}\ff^{(1)}$ contributes at the same order as $\ff^{(0)}\ff^{(0)}$. 

Moreover, we denote the order in $\varepsilon$ by a superscript $(n)$ and the order in the nonlinearity by a superscript $[m]$. In analogy with the expansion in $\varepsilon$, the powers of the coupling are written explicitly,
\begin{equation}
b_\mu=b^{[0]}_\mu+\xi\,b^{[1]}_\mu+\xi^2b^{[2]}_\mu+\dots,
\label{eq:xiexpansion}
\end{equation}
and similarly for the other amplitudes, where the powers of $\xi$ are counted through the dimensionless coupling $\xi_\nd$ of Sec.~\ref{sec:counting}. We drop the label $[0]$ when no confusion arises. The condition $k_\mu b^\mu=0$ leaves the component of $b_\mu$ along the null vector $k_\mu$ undetermined; it is a residual gauge mode.

\subsection{Harmonic content of $\calF$ and of $\fpr$}
\label{sec:harmonics}

Since the physical field is the real part of the complex one, the invariant has a non-oscillating part and a part oscillating at twice the phase,
\begin{gather}
\calF=\Fav+\Ftt\,e^{2i\theta/\varepsilon}+\Ftt^*\,e^{-2i\theta/\varepsilon},
\label{eq:Fharm}\\
\Fav=-\frac18\ff_{\mu\nu}\ff^{*\mu\nu},\qquad \Ftt=-\frac1{16}\ff_{\mu\nu}\ff^{\mu\nu}.
\label{eq:FavFtt}
\end{gather}
Here and below $\langle X\rangle$ denotes the average of $X$ over one period of the phase $\theta/\varepsilon$ at fixed, slowly varying amplitudes, i.e.\ the zero-frequency component of its harmonic expansion. Since $\fpr$ is a function of $\calF$, it contains all even harmonics,
\begin{equation}
\fpr=\zav+\sum_{n\neq0}\fpr_{2n\theta}\,e^{2ni\theta/\varepsilon},\qquad \fpr_{-2n\theta}=\fpr_{2n\theta}^*,
\label{eq:zetaharm}
\end{equation}
whose components are fixed by the constraint equations
\begin{equation}
\zav=\left\langle f'(\calF)\right\rangle,\qquad \fpr_{2n\theta}=\left\langle e^{-2ni\theta/\varepsilon}f'(\calF)\right\rangle.
\label{eq:constraints}
\end{equation}

These averages can be written in closed form for any $f$. With $\Ftt=|\Ftt|e^{i\gamma}$ and $\psi\equiv2\theta/\varepsilon+\gamma$, Eq.~\eqref{eq:Fharm} reads $\calF=\Fav+2|\Ftt|\cos\psi$, and the cycle average is a uniform average over $\psi$:
\begin{align}
\zav&=\frac1\pi\int_0^\pi f'\!\left(\Fav+2|\Ftt|\cos\psi\right)d\psi,\nonumber\\
\fpr_{2n\theta}&=\frac{e^{in\gamma}}{\pi}\int_0^\pi f'\!\left(\Fav+2|\Ftt|\cos\psi\right)\cos(n\psi)\,d\psi.
\label{eq:zetaint}
\end{align}
In particular $\fpr_{2n\theta}e^{-in\gamma}$ is real: the harmonics of $\fpr$ are phase-locked to $\Ftt$. For the polynomial models~\eqref{eq:fexp} the required moments are
\begin{align}
\left\langle\calF^N\right\rangle&=\sum_{j=0}^{\lfloor N/2\rfloor}\frac{N!}{(j!)^2(N-2j)!}\Fav^{N-2j}|\Ftt|^{2j}\nonumber\\
&=\left(\Fav^2-4|\Ftt|^2\right)^{N/2}P_N\!\left(\frac{\Fav}{\sqrt{\Fav^2-4|\Ftt|^2}}\right),
\label{eq:momentsN}
\end{align}
where $P_N$ is a Legendre polynomial and the square roots cancel identically, and
\begin{align}
\left\langle\calF^Ne^{-2i\theta/\varepsilon}\right\rangle&=\frac1{N+1}\frac{\partial\left\langle\calF^{N+1}\right\rangle}{\partial\Ftt^*}\nonumber\\
&=\sum_{j=0}^{\lfloor (N-1)/2\rfloor}\frac{N!\,\Fav^{N-1-2j}\Ftt^{\,j+1}\Ftt^{*j}}{j!\,(j+1)!\,(N-1-2j)!},
\label{eq:momentsharm}
\end{align}
with the derivative taken at fixed $\Ftt$, $|\Ftt|^2=\Ftt\Ftt^*$. The generating function is $\langle e^{s\calF}\rangle=e^{s\Fav}I_0(2s|\Ftt|)$, with $I_0$ the modified Bessel function. Hence
\begin{align}
\zav&=1+2\xi_2\Fav+3\xi_3\left(\Fav^2+2|\Ftt|^2\right)+\dots,\nonumber\\
\ztt&=2\xi_2\Ftt+6\xi_3\Fav\Ftt+\dots,\qquad
\fpr_{4\theta}=3\xi_3\Ftt^2+\dots
\label{eq:zetapoly}
\end{align}
For Born--Infeld, Eqs.~\eqref{eq:BI} and~\eqref{eq:zetaint} give complete elliptic integrals~\cite{Gradshteyn}. Defining $p\equiv1-2\Fav/M_{\rm BI}^4$, $q\equiv4|\Ftt|/M_{\rm BI}^4$ and $m\equiv2q/(p+q)$,
\begin{align}
\zav&=\frac{2\,K(m)}{\pi\sqrt{p+q}},\nonumber\\
\ztt&=\frac{2\,e^{i\gamma}}{\pi q\sqrt{p+q}}\Big[p\,K(m)-(p+q)\,E(m)\Big],
\label{eq:zetaBI}
\end{align}
where $K$ and $E$ are the complete elliptic integrals of the first and second kind with parameter $m$. These are real for $p>q$, i.e.\ for $\calF<M_{\rm BI}^4/2$ over the whole cycle, which is the Born--Infeld bound.

\subsection{Projection onto the fundamental harmonic}
\label{sec:projection}

With $F^{\mu\nu}=\frac12(\ff^{\mu\nu}e^{i\theta/\varepsilon}+{\rm c.c.})$ and Eq.~\eqref{eq:zetaharm}, the product $\fpr F^{\mu\nu}$ contains all odd harmonics. Its fundamental component, i.e.\ the coefficient of $e^{i\theta/\varepsilon}$, receives exactly two contributions: $\zav$ times the positive-frequency part of $F^{\mu\nu}$ and $\ztt e^{2i\theta/\varepsilon}$ times its negative-frequency part,
\begin{equation}
\left(\fpr F^{\mu\nu}\right)_{\theta}=\frac12\left(\zav\,\ff^{\mu\nu}+\ztt\,\ff^{*\mu\nu}\right).
\end{equation}
With the single-phase ansatz~\eqref{eq:ansatz} we impose the field equation on its fundamental harmonic, multiplying it by $e^{-i\theta/\varepsilon}$ and averaging over a cycle:
\begin{gather}
\left\langle e^{-i\theta/\varepsilon}\nabla_\mu\left(M^{\mu\nu}e^{i\theta/\varepsilon}\right)\right\rangle=\nabla_\mu M^{\mu\nu}+\frac i\varepsilon k_\mu M^{\mu\nu}=0,
\label{eq:projected}\\
M^{\mu\nu}\equiv\zav\,\ff^{\mu\nu}+\ztt\,\ff^{*\mu\nu}.
\label{eq:Nfrak}
\end{gather}
For the single-fundamental ansatz, only $\zav$ and $\ztt$ enter this projection. The second term of Eq.~\eqref{eq:Nfrak} is the beat between the $2\theta$ oscillation of $f'(\calF)$ and the negative-frequency part of the real field. It is absent if the coefficient of the Maxwell term is an external function, and it is what distinguishes the complete field equation from the one obtained by replacing $f'(\calF)$ with its average. The components of the field equation at $e^{\pm3i\theta/\varepsilon}$ and higher describe generated harmonics, which we do not solve here. For the quadratic model with only the fundamental present at zeroth order, the generated third harmonic has amplitude $\order(\xi)$. Its interference with the fundamental in quadratic observables has phases $\pm2\theta/\varepsilon$ and $\pm4\theta/\varepsilon$, with no zero-frequency component, while its own quadratic contribution starts at $\order(\xi^2)$. Explicitly nonlinear stress terms at first order are evaluated on the Maxwell seed. Thus the fundamental projection suffices for the retained cycle-averaged quadratic observables at first order, but not for the instantaneous field.

The same beat term is missed if one works with a complex potential, builds $\calF$ from the real part of $F_{\mu\nu}$, and sets only the $e^{i\theta/\varepsilon}$ component of the complex equation to zero. The real part of the complex equation is the NED equation, but the complex equation has an $e^{-i\theta/\varepsilon}$ component, proportional to $\ztt^*\ff^{\mu\nu}$, which a single-phase complex ansatz cannot balance. Including an $e^{-i\theta/\varepsilon}$ amplitude in the complex ansatz restores it, and the real part of the resulting field reproduces Eq.~\eqref{eq:projected}.

The projection has a direct physical meaning. Consider a field containing only the fundamental harmonic, and suppose that the fundamental component of $\nabla_\mu(\fpr F^{\mu\alpha})$ vanishes. The remainder contains only $e^{\pm3i\theta/\varepsilon}$ and higher odd harmonics, and its product with $F^\nu{}_\alpha$, which contains only $e^{\pm i\theta/\varepsilon}$, has no zero-frequency component. For the formal phase average at fixed slow coordinates, differentiation commutes with averaging, $\nabla_\mu\langle T^{\mu\nu}\rangle=\langle\nabla_\mu T^{\mu\nu}\rangle$, and Eq.~\eqref{eq:divT} gives
\begin{equation}
\nabla_\mu\left\langle T^{\mu\nu}_{\rm NED}\right\rangle=0.
\label{eq:Tconserved}
\end{equation}
The projected equation is thus a sufficient condition for the cycle-averaged energy--momentum tensor to be conserved. We use this in Sec.~\ref{sec:flux}.

\subsection{Power counting}
\label{sec:counting}

The coupling $\xi_n$ is dimensionful, so the statement that we work at first order in the nonlinearity requires a dimensionless measure of it. We introduce the dimensionless variables $\hat x^\mu=x^\mu/L$, where $L$ is the typical length introduced in Sec.~\ref{sec:ansatz}, which measures the scale of variation of the amplitude, the polarization and the background~\cite{MTW:1973}
, and $\hat A_\mu=A_\mu/A_0$, where $A_0$ is the typical size of the amplitude of the potential. Then $F_{\mu\nu}=(A_0/L)\hat F_{\mu\nu}$, $\calF=(A_0/L)^2\hat{\calF}$, and
\begin{gather}
f=\left(\frac{A_0}{L}\right)^2\left[\hat{\calF}+\sum_{n\ge2}\xind{n}\hat{\calF}^n\right],\nonumber\\
\xind{n}\equiv\xi_n\left(\frac{A_0}{L}\right)^{2(n-1)}.
\label{eq:xind}
\end{gather}
The overall factor drops out of the field equation. In the hatted variables the amplitudes and the phase of the ansatz are of order unity, and the dimensionless couplings $\xind{n}$ control the size of the nonlinear terms; by first order in $\xi$ we mean first order in $\xi_\nd\equiv\xind{2}$.

To interpret $\xind{n}$, note that each derivative acting on the phase brings a factor $1/\bar\lambda$, so the field strength of the wave is $E\sim A_0/\bar\lambda=A_0/(\varepsilon L)$. We define the nonlinearity parameters
\begin{equation}
\nlp_n\equiv\xi_nE^{2(n-1)},\qquad \nlp\equiv\nlp_2=\xi E^2,
\label{eq:beta}
\end{equation}
which measure the size of the $n$-th term of $f$ relative to the Maxwell term for a generic, non-null field of strength $E$. Then
\begin{equation}
\xind{n}=\nlp_n\,\varepsilon^{2(n-1)}.
\label{eq:xindbeta}
\end{equation}
The factor $\varepsilon^{2(n-1)}$ appears because the invariant of a nearly null wave is much smaller than $E^2$: by Eq.~\eqref{eq:EB}, $E$ and $B$ differ only through derivatives acting on the amplitude. In hatted variables $\langle\hat{\calF}\rangle=\order(1)$, while $\hat{\calF}_{2\theta}=\order(1)$ when $\Ftt^{(-1)}=0$ and $\order(\varepsilon^{-1})$ otherwise (Sec.~\ref{sec:zeroth}); in physical units, $\Fav\sim E^2\varepsilon^2$ and $|\Ftt|\lesssim E^2\varepsilon$.

The $n$-th term of $f$ contributes $n\xind{n}\langle\hat{\calF}^{n-1}\rangle$ to $\zav-1$, and by Eq.~\eqref{eq:momentsN} the moments are dominated by powers of $|\hat{\calF}_{2\theta}|$. The resulting sizes are listed in Table~\ref{tab:counting}. When $\Ftt^{(-1)}\neq0$, the cubic term has the same power of $\varepsilon$ as the quadratic one: higher-order terms are not suppressed by $\varepsilon$ but by the ratios $\nlp_n/\nlp_2$. Writing $\xi_n=c_n\Lambda^{-4(n-1)}$, with $\Lambda^2$ the intrinsic field scale of the theory and $c_n$ pure numbers, $\nlp_n=c_n(E/\Lambda^2)^{2(n-1)}$, so each further order costs a factor $(E/\Lambda^2)^2$. Truncating at the quadratic term requires $E\ll\Lambda^2$, which is the condition for the effective description to apply at all.

\begin{table}[t]
\caption{Contribution of the $n$-th term of $f$ to $\zav-1$, in units of the Maxwell term.}
\label{tab:counting}
\centering
\begin{tabular}{ccc}
\hline\hline
$n$ & $\Ftt^{(-1)}\neq0$ & $\Ftt^{(-1)}=0$ \\
\hline
2 & $\nlp_2\varepsilon^2$ & $\nlp_2\varepsilon^2$ \\
3 & $\nlp_3\varepsilon^2$ & $\nlp_3\varepsilon^4$ \\
4 & $\nlp_4\varepsilon^4$ & $\nlp_4\varepsilon^6$ \\
5 & $\nlp_5\varepsilon^4$ & $\nlp_5\varepsilon^8$ \\
$n$ & $\nlp_n\varepsilon^{2(n-1)-2\lfloor(n-1)/2\rfloor}$ & $\nlp_n\varepsilon^{2(n-1)}$\\
\hline\hline
\end{tabular}
\end{table}

For Born--Infeld, $\Lambda=M_{\rm BI}$ and the $c_n$ are of order unity; the series converges for $|\calF|<M_{\rm BI}^4/2$, while here $|\calF|\lesssim E^2\varepsilon\ll E^2$. For Euler--Heisenberg every term of the one-loop Lagrangian carries the same loop factor and one more power of $(eE/m_e^2)^2$, so that
\begin{gather}
\nlp_n\sim\frac{\alpha}{4\pi}c_n\left(\frac{E}{\Ec}\right)^{2(n-1)},\nonumber\\
\nlp=\frac{2\alpha}{45\pi}\left(\frac{E}{\Ec}\right)^2\simeq10^{-4}\left(\frac{E}{\Ec}\right)^2,
\end{gather}
where $\Ec=m_e^2/e\simeq1.3\times10^{18}$~V/m is the critical field. The expansion parameter is $(E/\Ec)^2$, and the series is asymptotic, with coefficients growing through Bernoulli numbers~\cite{Dunne:2004nc}; its truncation is controlled for $E\ll\Ec$.\footnote{The most intense lasers, $I\sim10^{23}$~W/cm$^2$ \cite{Yoon:2021ych}, give $E\simeq9\times10^{14}$~V/m, $E/\Ec\simeq7\times10^{-4}$ and $\nlp\sim5\times10^{-11}$.} Note that $\nlp_3\sim\nlp_2^2/\alpha$, so that at second order the cubic term would have to be included before the $\order(\xi_2^2)$ terms.

The first-order results of Sec.~\ref{sec:first} have relative sizes $\xi b^{[1]}/b^{[0]}\sim\xi_\nd=\nlp\varepsilon^2$ for the amplitude and $\xi_\nd/\varepsilon=\nlp\varepsilon$ for the averaged invariant. The expansion therefore requires
\begin{equation}
\nlp\,\varepsilon=\xi E^2\,\frac{\bar\lambda}{L}\ll1,
\label{eq:validity}
\end{equation}
which is weaker than the weak-field condition $\nlp\ll1$ and is implied by it; no separate ordering between $\xi_\nd$ and $\varepsilon$ needs to be imposed. Each $\xi$-dependent correction is smaller by $\nlp$ than the Maxwell post-geometric correction at the same order in $\varepsilon$, and is identified by its dependence on $\xi$ and, in several cases, on the polarization. The quantities $E$ and $\bar\lambda$ are frame dependent; $\nlp$ and $\varepsilon$ refer to the frame in which $L$ is defined, e.g.\ the source or the comoving frame, while the invariant statements are $\xi\Fav\sim\nlp\varepsilon^2$ and $\xi|\Ftt|\lesssim\nlp\varepsilon$.

To first order in the nonlinearity and for $E\ll\Lambda^2$, the results therefore depend on $f$ only through $\xi=f''(0)/2$, with
\begin{equation}
\zav=1+2\xi\Fav,\quad \ztt=2\xi\Ftt,\quad \fpr_{2n\theta}=0\ \ (|n|\ge2),
\label{eq:zetafirst}
\end{equation}
evaluated on the zeroth-order solution.

\subsection{Zeroth order: Maxwell geometric optics}
\label{sec:zeroth}

At zeroth order $\zav=1$ and $\ztt=0$, and Eq.~\eqref{eq:projected} is Maxwell's equation. In the Lorenz gauge, using $\nabla_\mu F^{\mu\nu}=\square A^\nu-R^\nu{}_\mu A^\mu$ and the ansatz~\eqref{eq:ansatz},
\begin{multline}
\nabla_\mu F^{\mu\nu}=\re\bigg\{\bigg[-\frac{k^2}{\varepsilon^2}a^\nu
+\frac i\varepsilon\left(2k^\mu\nabla_\mu a^\nu+(\nabla_\mu k^\mu)a^\nu\right)\\
+\square a^\nu-R^\nu{}_\mu a^\mu\bigg]e^{i\theta/\varepsilon}\bigg\}=0 .
\label{eq:maxwellop}
\end{multline}
At $\order(\varepsilon^{-2})$ this gives $k^2=0$, and differentiating, $k^\mu\nabla_\mu k_\nu=0$: the rays are affinely parametrized null geodesics. At $\order(\varepsilon^{-1})$ and $\order(\varepsilon^0)$,
\begin{align}
&2k^\mu\nabla_\mu b^\nu+(\nabla_\mu k^\mu)\,b^\nu=0,
\label{eq:transport0}\\
&2k^\mu\nabla_\mu c^\nu+(\nabla_\mu k^\mu)\,c^\nu=i\left(\square b^\nu-R^\nu{}_\mu b^\mu\right).
\label{eq:transportc}
\end{align}
Writing $b^{[0]\mu}=|b|h^\mu$, with $h_\mu h^{*\mu}=1$ and $k_\mu h^\mu=0$, and retaining any slowly varying overall phase in $h^\mu$, we find $k^\mu\nabla_\mu|b|=-\frac12|b|\nabla_\mu k^\mu$ and $k^\mu\nabla_\mu h^\nu=0$ up to a term along $k^\nu$, together with the wave-action conservation law $\nabla_\mu(|b|^2k^\mu)=0$.

We now evaluate the invariant order by order. At $\order(\varepsilon^{-2})$ both parts vanish,
\begin{equation}
\ff^{(-1)}_{\mu\nu}\ff^{(-1)*\mu\nu}=2\left[k^2|b|^2-|k\cdot b|^2\right]=0,\quad
\ff^{(-1)}_{\mu\nu}\ff^{(-1)\mu\nu}=0,
\end{equation}
which is the statement that the geometric-optics field is null. At $\order(\varepsilon^{-1})$ the terms containing $c_\mu$ vanish by the same identities, and
\begin{align}
\Fav^{(-1)}&=\frac12\im\left[b_\nu k^\mu\nabla_\mu b^{*\nu}\right],
\label{eq:Fav-1}\\
\Ftt^{(-1)}&=-\frac i8\left[k^\mu\nabla_\mu(b_\nu b^\nu)+2b^\mu b^\nu\nabla_\mu k_\nu\right].
\label{eq:Ftt-1}
\end{align}
At zeroth order $\Fav^{(-1)}=0$ by Eq.~\eqref{eq:transport0}. Using Eq.~\eqref{eq:transport0}, $\Ftt^{(-1)}=-\frac i8[2b^\mu b^\nu\nabla_\mu k_\nu-(\nabla_\mu k^\mu)b_\nu b^\nu]$, which vanishes when $\nabla_\mu k_\nu$, contracted along the polarization, reduces to its trace part $\frac12\nabla_\mu k^\mu$, i.e.\ when the bundle of rays expands isotropically around the ray. In general $\Ftt^{(-1)}$ measures the shear of the rays. It vanishes for the radial wave of Sec.~\ref{sec:radial}; from now on we restrict to shear-free bundles at zeroth order, for which $\Ftt^{(-1)}=0$.

The leading averaged invariant follows from an exact identity. In vacuum, Eq.~\eqref{eq:fieldeq} gives $\nabla_\mu(\fpr F^{\mu\nu}A_\nu)=\fpr F^{\mu\nu}\nabla_\mu A_\nu=-2\fpr\calF$, so that
\begin{equation}
\fpr\calF=-\frac12\nabla_\mu\left(\fpr F^{\mu\nu}A_\nu\right),\qquad
\langle\fpr\calF\rangle=-\frac12\nabla_\mu\left\langle\fpr F^{\mu\nu}A_\nu\right\rangle.
\label{eq:identity}
\end{equation}
The right-hand side is gauge invariant as a whole, since a gauge transformation $A_\nu\to A_\nu+\nabla_\nu\Lambda$ adds $\nabla_\mu(\fpr F^{\mu\nu}\nabla_\nu\Lambda)=0$. At zeroth order $\fpr=1$ and $\langle F^{\mu\nu}A_\nu\rangle=\frac12\re[\ff^{\mu\nu}a^*_\nu]$. In this product the term $\frac i\varepsilon k^\mu|a|^2$ is imaginary and drops, while the term $-\frac i\varepsilon a^\mu(k_\nu a^{*\nu})$ loses its $\varepsilon^{-1}$ through the exact Lorenz condition, so that
\begin{gather}
\langle F^{\mu\nu}A_\nu\rangle=\frac14\Kcal^\mu+\order(\varepsilon),\\
\Kcal^\mu\equiv2\re\left[2\nabla^{[\mu}b^{\nu]}b^*_\nu-b^\mu\nabla_\nu b^{*\nu}\right],
\end{gather}
and
\begin{equation}
\Fav^{(0)}=-\frac18\nabla_\mu\Kcal^\mu .
\label{eq:Fav0}
\end{equation}
This shows that the averaged invariant has no $\order(\varepsilon^{-2})$ or $\order(\varepsilon^{-1})$ part at zeroth order, and that it requires only the leading amplitude: $c_\mu$ enters $\langle F^{\mu\nu}A_\nu\rangle$ only at $\order(\varepsilon)$. The oscillating part at $\order(\varepsilon^0)$,
\begin{equation}
\Ftt^{(0)}=-\frac1{16}\left[\ff^{(0)}_{\mu\nu}\ff^{(0)\mu\nu}+2\ff^{(-1)}_{\mu\nu}\ff^{(1)\mu\nu}\right],
\end{equation}
does not depend on $d_\mu$, because $k_{[\mu}b_{\nu]}k^{[\mu}d^{\nu]}=0$ by the null and transversality conditions. It contains $c_\mu$, which can be eliminated using Eqs.~\eqref{eq:lorenz} and~\eqref{eq:transportc}; the explicit result is given in Sec.~\ref{sec:radial}.

\subsection{First order in the nonlinearity}
\label{sec:first}

At first order, $\zav-1$ and $\ztt$ in Eq.~\eqref{eq:projected} are evaluated on the zeroth-order solution, Eq.~\eqref{eq:zetafirst}, and are of $\order(\varepsilon^0)$ since $\Ftt^{(-1)}=0$.

At $\order(\varepsilon^{-2})$ the nonlinear term is proportional to $k_\mu\ff^{(-1)*\mu\nu}=-i[k^2b^{*\nu}-k^\nu(k_\mu b^{*\mu})]=0$, and vanishes identically. Hence $k^2=0$ also at first order, and the rays are unchanged. If $\Ftt^{(-1)}\neq0$, $\ztt$ acquires an $\order(\varepsilon^{-1})$ part, the $\order(\varepsilon^{-2})$ equation acquires a polarization-dependent source, and $k^2=\order(\xi)$: the wave induces a birefringence, which we do not consider since for isotropic radiation $\Ftt^{(-1)} = 0$.

At $\order(\varepsilon^{-1})$, using the Lorenz conditions~\eqref{eq:lorenz}, the projected equation becomes
\begin{multline}
\zav\left[2k^\mu\nabla_\mu b^\nu+(\nabla_\mu k^\mu)b^\nu\right]+(k^\mu\nabla_\mu\zav)\,b^\nu\\
-(b^\mu\nabla_\mu\zav)\,k^\nu-(k^\mu\nabla_\mu\ztt)\,b^{*\nu}\\
+\ztt\left[2b^{*\mu}\nabla_\mu k^\nu-(\nabla_\mu k^\mu)b^{*\nu}\right]\\
+k^\nu\left[2\ztt\nabla_\mu b^{*\mu}+b^{*\mu}\nabla_\mu\ztt\right]=0.
\label{eq:transport1vec}
\end{multline}
The terms containing only $\zav$ form the transport equation obtained when the coefficient of the Maxwell term is an external function $\zav$; the terms containing $\ztt$ come from the beat in Eq.~\eqref{eq:Nfrak}. When the bundle expands isotropically, $b^{*\mu}\nabla_\mu k^\nu=\frac12(\nabla_\mu k^\mu)b^{*\nu}$ up to a term along $k^\nu$, the square bracket of the third line drops, and the equation reduces to
\begin{multline}
\zav\left[2k^\mu\nabla_\mu b^\nu+(\nabla_\mu k^\mu)b^\nu\right]+(k^\mu\nabla_\mu\zav)\,b^\nu\\
-(k^\mu\nabla_\mu\ztt)\,b^{*\nu}\propto k^\nu .
\label{eq:transport1}
\end{multline}
The operator $2k^\mu\nabla_\mu+\nabla_\mu k^\mu$ has real coefficients and annihilates both $b^{[0]}$ and $b^{[0]*}$, and acting on $g\,v^\nu$ with $v^\nu$ in its kernel it gives $2(k^\mu\nabla_\mu g)v^\nu$. Both source terms are thus total derivatives along the ray. Inserting the expansion~\eqref{eq:xiexpansion} and using Eq.~\eqref{eq:zetafirst}, the first-order amplitude is
\begin{equation}
b^{[1]\nu}=-\Fav^{(0)}\,b^{[0]\nu}+\Ftt^{(0)}\,b^{[0]*\nu}+|b^{[0]}|\,\hp^{\nu},
\label{eq:b1}
\end{equation}
or, in terms of the harmonics of $\fpr$,
\begin{equation}
\xi\,b^{[1]\nu}=-\frac12\left(\zav-1\right)b^{[0]\nu}+\frac12\ztt\,b^{[0]*\nu}+\xi\,|b^{[0]}|\,\hp^{\nu},
\end{equation}
up to a component along $k^\nu$, which obeys a transport equation with a source and does not contribute to $\ff_{\mu\nu}$ at the orders considered.

The first two terms are the particular solution and they are local as the amplitude follows the local invariants, and nothing accumulates along the ray. When $\ztt b^{[0]*}$ is parallel to $b^{[0]}$, as for linear polarization, only the amplitude changes; for elliptical polarization the $b^{[0]*}$ term also changes the polarization state, again locally.

The last term is the general solution of the homogeneous equation. Here $\hp^\nu$ is any vector, not necessarily of unit norm, with $k_\nu\hp^\nu=0$ and $k^\mu\nabla_\mu\hp^\nu=0$ up to a term along $k^\nu$; like the parameters of $b^{[0]}_\mu$, it may differ from ray to ray. This term has the same form as the zeroth-order amplitude and can be reabsorbed into it, since
\begin{equation}
b^{[0]\nu}+\xi|b^{[0]}|\,\hp^\nu=|b^{[0]}|\left(h^\nu+\xi\hp^\nu\right)
\end{equation}
is again a solution of Eq.~\eqref{eq:transport0}, with polarization vector $h^\nu+\xi\hp^\nu$. Since $\hp^\nu$ is neither normalized nor parallel to $h^\nu$, it describes an $\order(\xi)$ change of the amplitude, the polarization and the overall phase of the zeroth-order wave. The split of $b_\mu$ into $b^{[0]}_\mu$ and $\xi b^{[1]}_\mu$ is therefore defined only up to this term, just as the split between $b_\mu$ and $\varepsilon c_\mu$ is defined only up to the homogeneous solutions of Eq.~\eqref{eq:transportc}.

We remove this ambiguity by setting $\hp^\nu=0$. With this choice $\xi b^{[1]}_\mu$ is entirely fixed by the local invariants and vanishes wherever they vanish. Far from the source, where $\Fav$ and $\Ftt$ vanish and $\fpr\to1$, the amplitude then reduces to $b^{[0]}_\mu$: the amplitude, polarization and phase of $b^{[0]}_\mu$ are those of the wave measured in the far zone, and $\xi b^{[1]}_\mu$ is the near-zone departure from them. Any other choice of $\hp^\nu$ amounts to a relabelling of these far-field parameters at $\order(\xi)$.

Contracting Eq.~\eqref{eq:transport1} with $b^*_\nu$, adding the complex conjugate and using $\nabla_\mu[(b^*_\nu b^{*\nu})k^\mu]=0$ at zeroth order gives the conservation law
\begin{equation}
\nabla_\mu\left(\Ncal k^\mu\right)=0,\qquad \Ncal\equiv\zav|b|^2-\re\left(\ztt\,b^*_\nu b^{*\nu}\right).
\label{eq:Ncal}
\end{equation}
Inserting Eq.~\eqref{eq:b1},
\begin{equation}
\Ncal=|b^{[0]}|^2\left[1+2\xi\re\left(\hp_\nu h^{*\nu}\right)\right],
\label{eq:Ncalval}
\end{equation}
so that, with $\hp^\nu=0$, $\Ncal=|b^{[0]}|^2$ is the wave action of the far-field wave, and
\begin{equation}
|b|^2=\left[2-\zav\right]|b^{[0]}|^2+\re\left(\ztt\,b^{[0]*}_\nu b^{[0]*\nu}\right).
\label{eq:bsq}
\end{equation}

The averaged invariant at first order follows from inserting Eq.~\eqref{eq:b1} in Eq.~\eqref{eq:Fav-1}. Only the beat term contributes, and
\begin{equation}
\Fav=\Fav^{(0)}-\frac1{4\varepsilon}\im\left[\left(k^\mu\nabla_\mu\ztt\right)b^*_\nu b^{*\nu}\right]+\order(\xi\varepsilon^0)+\order(\varepsilon).
\label{eq:Fav1}
\end{equation}
The displayed correction vanishes whenever $\im[(k^\mu\nabla_\mu\ztt)b^*\!\cdot b^*]=0$.
For the constant-phase angular profile of Sec.~\ref{sec:radial} this holds for linear polarization; linear polarization alone does not enforce this condition for a general beam with transverse phase structure. The $\order(\xi\varepsilon^0)$ term has not been computed; it requires a consistent expansion at the next order with the appropriate matching data.

% ======================================================================
\section{Energy flux and distance duality}\label{sec:flux}
% ======================================================================

\subsection{Cycle-averaged energy--momentum tensor}

With $F_{\mu\nu}=\frac12(\ff_{\mu\nu}e^{i\theta/\varepsilon}+{\rm c.c.})$ and $\ff_{\mu\nu}=\varepsilon^{-1}\ff^{(-1)}_{\mu\nu}+\dots$, the null and transversality conditions give
\begin{equation}
F_{\mu\alpha}F_\nu{}^\alpha=\frac{k_\mu k_\nu}{2\varepsilon^2}\left[|b|^2-\re\left(b_\lambda b^\lambda e^{2i\theta/\varepsilon}\right)\right]+\order(\varepsilon^{-1}).
\end{equation}
Since $\calF$ is at most of $\order(\varepsilon^{-1})$, the terms proportional to $g_{\mu\nu}$ in Eqs.~\eqref{eq:TNED} and~\eqref{eq:TEM} are subleading, and
\begin{equation}
\left\langle T^{\rm EM}_{\mu\nu}\right\rangle=\frac{|b|^2}{2\varepsilon^2}k_\mu k_\nu,\qquad
\left\langle T^{\rm NED}_{\mu\nu}\right\rangle=\frac{\Ncal}{2\varepsilon^2}k_\mu k_\nu,
\label{eq:Tav}
\end{equation}
up to $\order(\varepsilon^{-1})$, where $\Ncal$ is defined in Eq.~\eqref{eq:Ncal} and evaluated on the first-order solution in Eq.~\eqref{eq:Ncalval}. In the NED tensor the $2\theta$ part of $\fpr$ beats against the $2\theta$ part of $F_{\mu\alpha}F_\nu{}^\alpha$,
\begin{equation}
\left\langle T^{\rm NED}_{\mu\nu}\right\rangle-\zav\left\langle T^{\rm EM}_{\mu\nu}\right\rangle=-\frac{k_\mu k_\nu}{2\varepsilon^2}\re\left(\ztt\,b^*_\lambda b^{*\lambda}\right),
\end{equation}
so that $\langle\fpr T^{\rm EM}_{\mu\nu}\rangle\neq\zav\langle T^{\rm EM}_{\mu\nu}\rangle$, and the coefficient of $k_\mu k_\nu$ in $\langle T^{\rm NED}_{\mu\nu}\rangle$ is precisely the conserved current $\Ncal$ of Eq.~\eqref{eq:Ncal}.

This is not a coincidence. By Eq.~\eqref{eq:Tconserved}, $\langle T^{\rm NED}_{\mu\nu}\rangle$ is conserved whenever the projected equation holds, and at leading order
\begin{equation}
\nabla^\mu\left(\Ncal k_\mu k_\nu\right)=k_\nu\nabla^\mu\left(\Ncal k_\mu\right)+\Ncal k^\mu\nabla_\mu k_\nu=0
\end{equation}
implies $\nabla_\mu(\Ncal k^\mu)=0$ for null geodesic rays, without using the explicit solution. Both ingredients are essential. The correlation term is present in $\langle T^{\rm NED}_{\mu\nu}\rangle$ for any solution, while the corresponding term in the transport equation arises only from the beat term of Eq.~\eqref{eq:Nfrak}. Dropping the latter, one would conserve $\zav|b|^2$ instead of $\Ncal$, so that $\langle T^{\rm NED}_{\mu\nu}\rangle$ would not be conserved and the flux would appear to violate the distance-duality relation.

\subsection{Flux and the distance-duality relation}
For an observer $u^\mu$, with $n^\mu$ the unit spatial vector along the ray and $\omega=-u_\mu k^\mu$ the rescaled frequency (the physical angular frequency is $\Omega_{\rm phys}=\omega/\varepsilon$), $u^\mu n^\nu k_\mu k_\nu=-\omega^2$, and Eq.~\eqref{eq:fluxdef} gives
\begin{equation}
F_0[T^{\rm NED}]=\frac{\omega^2}{2\varepsilon^2}\Ncal,\qquad F_0[T^{\rm EM}]=\frac{\omega^2}{2\varepsilon^2}|b|^2 .
\label{eq:fluxes}
\end{equation}
Consider a narrow bundle of rays with cross-sectional area $A$. Choosing connecting vectors Lie transported along the rays gives the standard optical identity $A^{-1}dA/d\lambda=\nabla_\mu k^\mu$ along the affine parameter $\lambda$, $k^\mu\nabla_\mu=d/d\lambda$~\cite{Ellis1971}. Equation~\eqref{eq:Ncal} then gives $\Ncal A=$~const along the bundle, and the received and emitted fluxes are related by
\begin{equation}
\frac{F_0[T^{\rm NED}](x_0)}{F_0[T^{\rm NED}](x_e)}=\frac{A_e}{A_0}\left(\frac{\omega_0}{\omega_e}\right)^2=\frac{A_e}{A_0}\frac1{(1+z)^2}.
\end{equation}
For an isotropic source of luminosity $L_e$ this gives $F_0=L_e/[4\pi D_\mathrm{G}^2(1+z)^2]$, where $D_\mathrm{G}$ is the area distance, so that the luminosity distance is $D_\mathrm{L}=(1+z)D_\mathrm{G}$. Etherington's reciprocity theorem, $D_\mathrm{G}=(1+z)D_\mathrm{A}$~\cite{Etherington1933,Ellis1971}, then gives
\begin{equation}
\eta_{\rm duality}\equiv\frac{D_\mathrm{L}}{(1+z)^2D_\mathrm{A}}=1,
\label{eq:eta1}
\end{equation}
at the retained leading radiative order and first order in the weak quadratic coupling, for a shear-free bundle without an independent electromagnetic background and without assuming FLRW symmetry. The Maxwell flux instead satisfies
\begin{equation}
F_0[T^{\rm EM}]=F_0[T^{\rm NED}]\left[2-\zav+\frac{\re\left(\ztt\,b^{*}_\nu b^{*\nu}\right)}{|b|^2}\right],
\label{eq:FEMNED}
\end{equation}
with $\hp^\nu=0$. Neither $F_0[T^{\rm EM}]$ nor $\zav F_0[T^{\rm EM}]$ dilutes as the inverse area of the bundle: they are energy currents of non-conserved quantities, and as discussed in Sec.~\ref{sec:matter} neither is the energy delivered to a detector.

% ======================================================================
\section{Outgoing radial wave in FLRW}\label{sec:radial}
% ======================================================================

\subsection{Rays}

We now consider an outgoing radial wave propagating in absence of background fields and emitted by a source at the origin of the metric~\eqref{eq:FLRW}, with retarded time $u\equiv\eta-r$,
\begin{equation}
k_\mu=\kk(u)\,(-1,1,0,0),\qquad \theta=-\int^{u}\kk(u')\,du'.
\label{eq:kradial}
\end{equation}
The wave vector is null, $k^\mu\nabla_\mu k_\nu=0$, and on scalars $k^\mu\nabla_\mu=(\kk/a^2)(\partial_\eta+\partial_r)$, so that any function of $u$ alone is constant along the rays. The expansion of the bundle is
\begin{equation}
\nabla_\mu k^\mu=\frac{2\kk}{a^2}\left(\frac1r+H\right).
\label{eq:divk}
\end{equation}
We now show by direct computation that the bundle has no shear. The Christoffel symbols with two angular indices are $\Gamma^\eta_{\vartheta\vartheta}=Hr^2$, $\Gamma^r_{\vartheta\vartheta}=-r$, $\Gamma^\eta_{\phi\phi}=Hr^2\sin^2\vartheta$ and $\Gamma^r_{\phi\phi}=-r\sin^2\vartheta$, so that
\begin{align}
\nabla_\vartheta k_\vartheta&=-\Gamma^\eta_{\vartheta\vartheta}k_\eta-\Gamma^r_{\vartheta\vartheta}k_r=\kk r^2\left(\frac1r+H\right)\nonumber\\
&=\frac12(\nabla_\mu k^\mu)\,g_{\vartheta\vartheta},\nonumber\\
\nabla_\phi k_\phi&=\frac12(\nabla_\mu k^\mu)\,g_{\phi\phi},\qquad \nabla_\vartheta k_\phi=0,
\label{eq:noshear}
\end{align}
while all mixed components $\nabla_\vartheta k_\eta$, $\nabla_\vartheta k_r$, $\nabla_\phi k_\eta$, $\nabla_\phi k_r$ vanish. In the angular directions $\nabla_\mu k_\nu$ is pure trace: the bundle expands isotropically, as expected from the conformal flatness of the metric, and for any vector $v^\mu$ with only angular components $v^\mu\nabla_\mu k^\nu=\frac12(\nabla_\mu k^\mu)v^\nu$ exactly. Hence $\Ftt^{(-1)}=0$ at zeroth order, $k^2=0$ at first order, and all the results of Sec.~\ref{sec:first} apply. We also introduce the auxiliary null vector
\begin{equation}\label{eq:def_l}
l_\mu=-\frac{a^2}{2\kk}(1,1,0,0),\qquad k_\mu l^\mu=-1,
\end{equation}
for which $b^\mu l^\nu\nabla_\mu k_\nu=0$ for any angular $b^\mu$.

\subsection{Zeroth order}

We take the polarization vector
\begin{equation}
h^\mu=\left(0,0,\frac{\cos\Xi}{ar},\frac{e^{i\delta}\sin\Xi}{ar\sin\vartheta}\right),
\label{eq:h}
\end{equation}
with $h_\mu h^{*\mu}=1$ and $k_\mu h^\mu=0$, parallel transported along the rays for constant $\Xi$ and $\delta$. The angle $\Xi$ is the polarization angle measured from $\hat\vartheta$ and $\delta$ the relative phase of the two components, $\delta=0$ corresponding to linear polarization. The leading amplitude is
\begin{equation}
b^{[0]}_\mu=\frac{\bb(u)}{ar}h_\mu,\qquad
b_\vartheta=\bb\cos\Xi,\quad b_\phi=\bb\,e^{i\delta}\sin\Xi\sin\vartheta,
\label{eq:b0radial}
\end{equation}
where $\bb(u)$ is a real function fixed by the emission history of the source. Its relation to the emitted directional luminosity is given below. It satisfies Eq.~\eqref{eq:transport0} identically, $|b|^2=\bb^2/(a^2r^2)$, and the wave action is conserved, $\nabla_\mu(|b|^2k^\mu)=(a^4r^2)^{-1}(\partial_\eta+\partial_r)(\kk\bb^2)=0$. Equation~\eqref{eq:h} describes a beam that is locally uniform around each ray; since, by the hairy ball theorem, no continuous tangent vector field without zeros exists on the sphere, a globally smooth spherical wave requires an angular profile, and the angular factors below, which diverge at the poles, reflect this choice. The general results of Secs.~\ref{sec:first} and~\ref{sec:flux} do not depend on it.

The subleading amplitude is decomposed as
\begin{equation}
c_\mu=c_\parallel h_\mu+c_l\,l_\mu+c_k k_\mu+c_\perp h^\perp_\mu,
\end{equation}
where $h^\perp_\mu=ar(0,0,-\sin\Xi,e^{i\delta}\cos\Xi\sin\vartheta)$ is the angular unit vector with $h^\perp_\mu h^{*\mu}=0$. The Lorenz condition~\eqref{eq:lorenz} fixes
\begin{equation}
c_l=-i\nabla_\mu b^\mu=-i\frac{\bb\cos\Xi\cot\vartheta}{a^2r^2},
\end{equation}
which vanishes only for $\Xi=\pi/2$; $c_k$ is pure gauge, and $c_\parallel$, $c_\perp$ obey Eq.~\eqref{eq:transportc}. None of them are needed below.

Evaluating Eq.~\eqref{eq:Fav0}, the averaged invariant is
\begin{equation}
\Fav^{(0)}=-\frac{\bb^2\cos2\Xi}{4a^4r^4}.
\label{eq:Fav0radial}
\end{equation}
For the oscillating part, eliminating $c_\mu$ with Eqs.~\eqref{eq:lorenz} and~\eqref{eq:transportc}, and using the absence of shear and $b^\mu l^\nu\nabla_\mu k_\nu=0$,
\begin{align}
\Ftt^{(0)}&=\frac18\left(\nabla_\mu b^\mu\right)^2-\frac14b^\mu\nabla_\mu\left(\nabla_\nu b^\nu\right)+\frac18b_\nu\left(\square b^\nu-R^\nu{}_\mu b^\mu\right)\nonumber\\
&\quad-\frac14\left(\nabla_{[\mu}b_{\nu]}\right)\left(\nabla^{[\mu}b^{\nu]}\right)\nonumber\\
&=\frac{\bb^2\,\Pi_\delta\,(1+\cos^2\vartheta)}{8a^4r^4\sin^2\vartheta},\qquad \Pi_\delta\equiv\cos^2\Xi-e^{2i\delta}\sin^2\Xi .
\label{eq:Ftt0radial}
\end{align}
We have checked Eqs.~\eqref{eq:Fav0radial} and~\eqref{eq:Ftt0radial} against a direct evaluation of Eq.~\eqref{eq:FavFtt} with an explicitly constructed $c_\mu$ in the limit $a=1$. Neither depends on $\kk$ or on the derivative of $\bb$, and the real invariant is
\begin{equation}
\calF=-\frac{\bb^2\cos2\Xi}{4a^4r^4}+\frac{\bb^2(1+\cos^2\vartheta)}{4a^4r^4\sin^2\vartheta}\re\left\{\Pi_\delta\,e^{2i\theta/\varepsilon}\right\}+\order(\varepsilon).
\end{equation}
Relative to the energy density $u_{\rm EM}=\omega^2|b|^2/(2\varepsilon^2)$ measured by a comoving observer, with $\omega=\kk/a$,
\begin{equation}
\frac{\Fav^{(0)}}{u_{\rm EM}}=-\frac{\varepsilon^2\cos2\Xi}{2\kk^2r^2},
\end{equation}
i.e.\ the square of the physical reduced wavelength over the physical distance $ar$: the invariant is a near-zone effect. By Eq.~\eqref{eq:EB}, a wave polarized along $\hat\vartheta$ ($\Xi=0$) is locally magnetic dominated and one polarized along $\hat\phi$ electric dominated; rotating the polarization by $\pi/2$ interchanges the two, as required by electric--magnetic duality, under which $\calF\to-\calF$.

\subsection{First order}

From Eqs.~\eqref{eq:zetafirst},~\eqref{eq:Fav0radial} and~\eqref{eq:Ftt0radial}, for any $f$,
\begin{equation}
\zav-1=-\frac{\xi\bb^2\cos2\Xi}{2a^4r^4},\qquad \ztt=\frac{\xi\bb^2\,\Pi_\delta(1+\cos^2\vartheta)}{4a^4r^4\sin^2\vartheta},
\end{equation}
and Eq.~\eqref{eq:b1} gives
\begin{equation}
b^{[1]}_\mu=\frac{\bb^2}{4a^4r^4}\left[\cos2\Xi\,b^{[0]}_\mu+\frac{\Pi_\delta(1+\cos^2\vartheta)}{2\sin^2\vartheta}\,b^{[0]*}_\mu\right],
\end{equation}
\begin{equation}
|b|^2=\frac{\bb^2}{a^2r^2}\left[1+\frac{\xi\bb^2\cos2\Xi\,(2+\sin^2\vartheta)}{4a^4r^4\sin^2\vartheta}\right].
\label{eq:bsqradial}
\end{equation}
For linear polarization, $\delta=0$, $\Pi_0=\cos2\Xi$ and $b_\mu=b^{[0]}_\mu[1+\xi\bb^2\cos2\Xi(2+\sin^2\vartheta)/(8a^4r^4\sin^2\vartheta)]$: only the amplitude changes. For elliptical polarization the $b^{[0]*}$ term mixes the two helicities and changes the polarization state locally. Since $\Ftt^{(0)}\propto\bb^2(u)/(a^4r^4)$, $k^\mu\nabla_\mu\ztt=-4(\kk/a^2)(H+1/r)\ztt$, and Eq.~\eqref{eq:Fav1} gives
\begin{multline}
\Fav=-\frac{\bb^2\cos2\Xi}{4a^4r^4}\\
-\frac{\xi\kk\bb^4}{8\varepsilon a^8r^6}\left(H+\frac1r\right)\frac{1+\cos^2\vartheta}{\sin^2\vartheta}\sin^22\Xi\sin2\delta+\order(\xi\varepsilon^0)+\order(\varepsilon). 
\label{eq:Fav1radial}
\end{multline}
For this angular profile the displayed first-order invariant correction is proportional to $\sin^22\Xi\sin2\delta$, or equivalently $UV$ below. It vanishes for linear and circular polarization and for some other elliptical states; it is nonzero for generic elliptical states of this profile. No conclusion follows for the omitted $\order(\xi\varepsilon^0)$ terms. The scalar defining the conserved current is $\Ncal=\bb^2/(a^2r^2)$ for $\hp^\nu=0$.

\subsection{Flux and luminosity distance}

For a comoving observer, $u^\mu=a^{-1}(1,0,0,0)$, $n^\mu=a^{-1}(0,1,0,0)$ and $\omega=\kk/a$, so that
\begin{equation}
\left\langle T^{\rm NED}_{\mu\nu}\right\rangle=\frac{\bb^2}{2\varepsilon^2a^2r^2}k_\mu k_\nu,\qquad F_0[T^{\rm NED}]=\frac{\kk^2\bb^2}{2\varepsilon^2a^4r^2},
\label{eq:fluxradial}
\end{equation}
with no first-order correction to this leading radiative coefficient for fixed far-field amplitude. Let $(\eta_e,r_e)$ be a matching event on a ray observed at $(\eta_0,r_0)$, so $\eta_0-\eta_e=r_0-r_e$ and $1+z=a_0/a_e$. Within the locally specified angular profile the directional power crossing the matching sphere is

\begin{equation}
\frac{dL_e}{d\Omega_e}=a_e^2r_e^2 F_0[T^{\rm NED}](\eta_e,r_e)
=\frac{\kk^2\bb^2}{2\varepsilon^2 a_e^2}.
\end{equation}
This fixes $\bb^2$ given the emitted directional luminosity and $\kk$, rather than fixing the microscopic current of the emitter. Along a given ray $a^2dL/d\Omega_e$ is constant, while the proper power redshifts. For constant conformal parameters $\bb,\kk$ the power is independent of radius at fixed conformal time. For an isotropic source $L_e=4\pi\,dL_e/d\Omega_e$; otherwise this expression defines an isotropic-equivalent luminosity in the chosen direction. In the point-source approximation, with matching radius much larger than the wavelength but negligible on propagation and cosmological scales, $D_\mathrm{L}^2=L_e/(4\pi F_0[T^{\rm NED}](\eta_0,r_0))$ gives $D_\mathrm{L}=(1+z)a_0r_0$ and $D_\mathrm{A}=a_er_0$, hence $\etaD=1$ at the retained order. The finite matching-surface result should not be identified with point-source distances without this approximation. The Maxwell flux is instead
\begin{equation}
F_0[T^{\rm EM}]=F_0[T^{\rm NED}]\left[1+\frac{\xi\bb^2\cos2\Xi\,(2+\sin^2\vartheta)}{4a^4r^4\sin^2\vartheta}\right],
\label{eq:FEMradial}
\end{equation}
so that $a^2r^2 F_0[T^{\rm EM}]$ generally contains an additional polarization-dependent radial factor $\propto r^{-4}$, even at fixed conformal time. It is not the directional emitted power defined by the field--matter energy balance.

\subsection{Trace and equation of state}

At leading order $\langle T^{\rm NED}_{\mu\nu}\rangle\propto k_\mu k_\nu$ is traceless, and the beam has $w=1/3$ at $\order(\varepsilon^{-2})$. The trace itself is fixed exactly by Eq.~\eqref{eq:trace}, and at first order it requires only the zeroth-order invariants. Using Eq.~\eqref{eq:momentsN} with $N=2$,
\begin{equation}
\left\langle T^{\rm NED}\right\rangle=-4\xi\left\langle\calF^2\right\rangle=-4\xi\left(\Fav^2+2|\Ftt|^2\right),
\end{equation}
and for the radial wave, with $|\Pi_\delta|^2=1-\sin^22\Xi\cos^2\delta$,
\begin{equation}
\left\langle T^{\rm NED}\right\rangle=-\frac{\xi\bb^4}{4a^8r^8}\left[\cos^22\Xi+\frac{|\Pi_\delta|^2(1+\cos^2\vartheta)^2}{2\sin^4\vartheta}\right].
\end{equation}
With the energy density $\rho=\kk^2\bb^2/(2\varepsilon^2a^4r^2)$ measured by a comoving observer, Eq.~\eqref{eq:eos} gives
\begin{equation}
w-\frac13=-\frac{\xi\varepsilon^2\bb^2}{6\kk^2a^4r^6}\left[\cos^22\Xi+\frac{|\Pi_\delta|^2(1+\cos^2\vartheta)^2}{2\sin^4\vartheta}\right],
\end{equation}
which is negative for $\xi>0$ and of relative order $\nlp\varepsilon^4$: the breaking of conformal invariance by a single beam is a near-zone effect, suppressed by the nullness of the wave. Unlike the remaining $\order(\varepsilon^0)$ terms of $\langle T^{\rm NED}_{\mu\nu}\rangle$, which we have not computed, the trace is completely determined. This suppression is specific to a single beam: for radiation arriving from many directions, the invariant of non-collinear waves is not suppressed by $\varepsilon$, $\langle\calF^2\rangle\sim\rho^2$, and $w-1/3$ is of order $\xi\rho\sim\nlp$.

% ======================================================================
\section{Polarization and spectral averaging}\label{sec:avg}
% ======================================================================

\subsection{Stokes parameters}

On the orthonormal angular basis $(\hat\vartheta,\hat\phi)$ the components of the leading amplitude are $b_1=\bb\cos\Xi/(ar)$ and $b_2=\bb e^{i\delta}\sin\Xi/(ar)$, and we define 
the Stokes parameters
\begin{equation}
I=|b_1|^2+|b_2|^2,\quad Q=|b_1|^2-|b_2|^2,\quad U+iV=2b_1^*b_2 .
\end{equation}
For the coherent wave $Q=I\cos2\Xi$, $U=I\sin2\Xi\cos\delta$ and $V=I\sin2\Xi\sin\delta$. For an ensemble of realizations, with average $\EE[\,\cdot\,]$, the coherency matrix is
\begin{equation}
\rho_{AB}\equiv\EE\left[b_Ab_B^*\right]=\frac12\begin{pmatrix}\EE[I]+\EE[Q]&\EE[U]-i\EE[V]\\ \EE[U]+i\EE[V]&\EE[I]-\EE[Q]\end{pmatrix}.
\end{equation}
Since $\bb^2\Pi_\delta/(a^2r^2)=b_1^2-b_2^2$ and $b^*_\nu b^{*\nu}=b_1^{*2}+b_2^{*2}$, the results of Sec.~\ref{sec:radial} read
\begin{gather}
\Fav^{(0)}=-\frac{Q}{4a^2r^2},\qquad \Ftt^{(0)}=\frac{(b_1^2-b_2^2)(1+\cos^2\vartheta)}{8a^2r^2\sin^2\vartheta},\\
\re\left(\Ftt^{(0)}b^*_\nu b^{*\nu}\right)=\frac{IQ\,(1+\cos^2\vartheta)}{8a^2r^2\sin^2\vartheta},\nonumber\\
\im\left(\Ftt^{(0)}b^*_\nu b^{*\nu}\right)=-\frac{UV\,(1+\cos^2\vartheta)}{8a^2r^2\sin^2\vartheta},
\end{gather}
and the first-order results become
\begin{gather}
\Fav=-\frac{Q}{4a^2r^2}-\frac{\xi\kk}{4\varepsilon a^4r^2}\left(H+\frac1r\right)\frac{1+\cos^2\vartheta}{\sin^2\vartheta}\,UV,
\label{eq:FavStokes}\\
F_0[T^{\rm EM}]-F_0[T^{\rm NED}]=\frac{\omega^2}{2\varepsilon^2}\,\frac{\xi\,(2+\sin^2\vartheta)}{4a^2r^2\sin^2\vartheta}\,IQ .
\label{eq:fluxStokes}
\end{gather}
The leading averaged invariant is linear in the Stokes parameters, so its ensemble average requires only the coherency matrix. The first-order effects are quadratic, and their averages require the fourth moments of the amplitudes, $\EE[IQ]$ and $\EE[UV]$. Three cases are of interest.

\emph{Coherent wave.} The averages are the products of the Stokes parameters of the wave.

\emph{Uniform polarization angle.} For fixed $\bb$ and $\delta$ and $\Xi$ uniformly distributed, $\EE[Q]=\EE[IQ]=0$, so that $\Fav^{(0)}$ and the flux discrepancy vanish, but $\EE[UV]=\bb^4\sin2\delta/(4a^4r^4)$ does not, unless $\delta$ is also uniformly distributed or $\sin2\delta=0$.

\emph{Chaotic light.} Radiation emitted by a large number of independent sources, such as a thermal photosphere, has jointly Gaussian, circular complex amplitudes~\cite{MandelWolf}. The Gaussian moment theorem gives $\EE[|b_A|^4]=2\rho_{AA}^2$ and $\EE[(b_1^*b_2)^2]=2\rho_{21}^2$, so that
\begin{equation}
\EE[IQ]=2\,\EE[I]\,\EE[Q],\qquad \EE[UV]=2\,\EE[U]\,\EE[V].
\end{equation}
Both vanish for unpolarized radiation; for partially polarized thermal light they are twice the values obtained from the mean Stokes parameters. These ensemble averages assume that each realization is quasi-monochromatic, i.e.\ that its coherence time is much longer than the period, so that the cycle average can be taken at fixed amplitudes.

\subsection{Superposition of wavelengths}

A realistic source emits a spectrum, thus in general we have to consider a superposition of modes propagating on the same rays, this can be written as
\begin{equation}
A_\mu=\sum_j\re\left\{b_{j\mu}e^{i\theta_j/\varepsilon}\right\},\qquad \theta_j=-\int^u\kk_j(u')\,du',
\end{equation}
so that all wave vectors $k_{j\mu}=\kk_j\hat k_\mu$ are proportional to the common null geodesic vector $\hat k_\mu=-\nabla_\mu u$. For discrete modes whose conformal frequencies are approximately constant during a centered time window of duration $\mathcal T$, the normalized average of a difference-phase factor is, up to its initial phase,
\begin{equation}
\frac1{\mathcal T}\int_{-\mathcal T/2}^{\mathcal T/2}
 e^{i\Delta\kk\,\eta/\varepsilon}d\eta
=\operatorname{sinc}\!\left(\frac{\Delta\kk\,\mathcal T}{2\varepsilon}\right),
\end{equation}
where $\operatorname{sinc}x=\sin x/x$. Thus cross terms are small for well-separated frequencies when the window is still short on slow scales. In a continuum, arbitrarily close frequencies preclude this argument uniformly. Instead one may assume an incoherent, locally stationary spectrum with diagonal cross-spectral density, $\EE[b_A(\kk)b_B^*(\kk')]=S_{AB}(\kk)\delta(\kk-\kk')$ in a convention absorbing Fourier normalization into $S_{AB}$. The delta function is a statistical assumption, not the limit of the normalized finite-time average. Under these assumptions, and for the common angular profile, the zeroth-order invariant is additive,
\begin{align}
\Fav^{(0)}&=\sum_j\Fav^{(0)}_j=-\frac1{4a^2r^2}\sum_jQ_j\nonumber\\
&\to-\frac1{4a^2r^2}\int d\kk\,Q(\kk),
\end{align}
Here $Q(\kk)$ is a potential-amplitude Stokes spectral density. In terms of the leading energy-flux Stokes density per unit physical angular frequency, $Q(\kk)d\kk=2\mathcal Q_{\Omega}d\Omega/\Omega^2$, with $\Omega=\kk/(a\varepsilon)$ locally. Accordingly,
\begin{equation}
\Fav^{(0)}=-\frac1{2a^2r^2}\int d\Omega\,\frac{\mathcal Q_{\Omega}}{\Omega^2}.
\end{equation}
The relevant integral is not the ordinary bolometric energy-flux Stokes parameter. At each frequency a sufficient cancellation condition is $\int d\Xi\,p(\Xi,\kk)I(\Xi,\kk)\cos2\Xi=0$; uniform angles alone suffice only if the intensity weighting is uniform. Coherently superposed components at the same frequency must first be combined as fields, rather than adding their Stokes parameters.

At first order the superposition is no longer linear. The projected equation for mode $j$, obtained by projecting onto $e^{i\theta_j/\varepsilon}$, contains $\zav\ff_j^{\mu\nu}$ with $\zav$ built from all the modes, the self-beat $\fpr_{2\theta_j}\ff_j^{*\mu\nu}$, and the pair terms $\fpr_{\theta_i+\theta_j}\ff_i^{*\mu\nu}$ and $\fpr_{\theta_j-\theta_i}\ff_i^{\mu\nu}$, $i\neq j$, where $\fpr_{\theta_i\pm\theta_j}$ are the components of $f'(\calF)$ at the sum and difference phases. These terms are phase coherent with mode $j$ whatever the phases of mode $i$, survive the random-phase average, and are of the same order as the single-mode terms. The first-order amplitudes are therefore not superpositions of the single-mode results of Sec.~\ref{sec:first}. For modes that remain collinear on a common shear-free affine metric-null congruence, the retained radiative products $F_{\mu\alpha}F_\nu{}^\alpha$ are proportional to $\hat k_\mu\hat k_\nu$. If the coupled mode equations are solved with all resonant channels contributing to the average, and the specified statistical average makes the residual orthogonal to the field in the averaged energy balance, then $\langle T^{\rm NED}_{\mu\nu}\rangle=\tilde{\Ncal}\hat k_\mu\hat k_\nu/(2\varepsilon^2)$ and Eq.~\eqref{eq:divT} yields $\nabla_\mu(\tilde{\Ncal}\hat k^\mu)=0$ at the retained order. Under those conditions the bolometric flux obeys the same area-and-redshift dilution law as in Sec.~\ref{sec:flux}. Random phases alone do not demonstrate this closure for arbitrary spectra, and a general coupled spectral solution is left for future work.

% ==========================================================================
\section{Conclusions}
\label{sec:conclusions}

In this work we revisited the cosmic distance duality relation (DDR) in nonlinear electrodynamics (NED) of the form $f(\cal{F})$, starting from the complete field--matter system and at first order in the nonlinearity. The DDR assumes the conservation of the photon number, so one naively would expect that in the context of the NED, this would be violated. However, in this work we showed explicitly the DDR holds in NED within the context of General Relativity and in the absence of background fields, despite previous claims.

We begun our analysis by noting that the energy of radiation is measured by absorbing it in charged matter, and the flux delivered to a detector is the energy current of the full NED energy--momentum tensor, $F_0[T^{\rm NED}]$, not that of the classical Maxwell one. The Maxwell tensor, which an observer reconstructs from the measured electric and magnetic fields, exchanges energy with matter at a different rate and is not conserved wherever $\fpr$ varies, so its flux is not the energy delivered to the detector.

We then solved the complete field equation in geometric optics, to first post-geometric order and first order in the nonlinearity parameter. In NED the coefficient of the Maxwell term is not an external field: it is fixed by the invariant of the wave itself. Since $\calF$ is quadratic in the field, $\fpr$ oscillates at twice the frequency of the wave, and we gave its harmonics in closed form for any $f$. The beat between the $2\theta$ harmonic of $\fpr$ and the negative-frequency part of the real field adds a term to the transport equation of the amplitude, and a correlation term to the cycle-averaged energy--momentum tensor. Both are lost if $\fpr$ is replaced by its average. To first order, the corrections are of relative size $\nlp\varepsilon$, with $\nlp=\xi E^2$, and depend on $f$ only through $\xi=f''(0)/2$.

Our main result is that the field equation projected onto the fundamental harmonic is exactly the condition for the averaged NED energy--momentum tensor to be conserved. At leading order this tensor is $\Ncal k_\mu k_\nu/(2\varepsilon^2)$, where $\Ncal$ is a conserved current, so the flux dilutes as the inverse area of the ray bundle and $\etaD=1$. This holds for any Lagrangian $f$, in the absence of background fields, for any isotropically expanding bundle, and without assuming FLRW symmetry; it also holds for the bolometric flux of a spectrum. An apparent violation of the DDR appears only if the flux is computed with the Maxwell tensor, or with $\zav T^{\rm EM}_{\mu\nu}$, i.e.\ if the correlation between the oscillations of $\fpr$ and of the field is neglected, as neither quantity is conserved, and neither is what a detector measures. Nonlinearities of this type therefore do not leave an imprint on tests of the DDR, and an observed violation would point to other physics, such as photon conversion or a departure from metric gravity.

Also, using an outgoing radial wave in an expanding universe we verified explicitly that our results hold and we computed the invariant carried by the wave. We found that the bundle has no shear, so the rays remain null geodesics at first order. The averaged invariant is then a near-zone effect, suppressed by the square of the wavelength over the distance, and depends on the polarization through the Stokes parameter $Q$. At first order in the coupling it receives a correction that requires elliptical polarization and the first-order amplitude is local: it follows the local invariants and vanishes in the far zone, where the wave is described by its far-field amplitude, and for elliptical polarization it mixes the two helicities. The luminosity of the source is independent of the sphere on which it is evaluated, while the Maxwell flux carries a polarization-dependent near-zone term $\propto r^{-4}$. The trace of the energy--momentum tensor gives $w<1/3$ for $\xi>0$, with a correction of order $\nlp\varepsilon^4$ for a single beam, but of order $\nlp$ for radiation arriving from many directions.

Expressing the results in terms of Stokes parameters, we found that the leading averaged invariant is linear in them, so its ensemble average requires only the coherency matrix, while the first-order effects require fourth moments of the amplitudes. These vanish for unpolarized radiation and, for partially polarized chaotic light, are twice the values obtained from the mean Stokes parameters. For a superposition of wavelengths, the first-order amplitudes are not superpositions of the single-mode results, but the DDR is unaffected for the total flux.

More broadly, our results show that the DDR is more robust than previously thought: the nonlinearities of the electromagnetic sector do not break it, but leave their imprint elsewhere, in the local structure of the field carried by the wave. We find the invariant depends on both the wave polarization and the NED coupling, at first order, for elliptically polarized waves, thus potentially providing further ways to test these theories. With the rapid progress of high-intensity laser facilities, polarimetry of strongly magnetized astrophysical sources, and precision tests of the fine-structure constant, nonlinear electrodynamics is moving from a theoretical curiosity to a testable sector of fundamental physics, and we hope that the framework developed here will help connect these different probes.

% ==========================================================================

\textit{Numerical Analysis Files}: The Mathematica codes used by the authors in the analysis of the paper will be made publicly available at \href{https://github.com/snesseris}{https://github.com/snesseris/nonlinear-electrodynamics} upon publication.\\

\section*{Acknowledgements}
The authors would like to thank G.~Alestas, M.~Caldarola, E.~Komatsu, and I.~Ocampo for feedback and useful discussions on an early version of the draft, and J.~Lee for help with the \texttt{Ricci} package. 

Symbolic cross-checks of the analytic results, as well as literature searches and editing of parts of the text, were also carried out with the assistance of \texttt{Claude} (Anthropic) and \texttt{GPT-6.2} (OpenAI ChatGPT). All results were independently derived and verified by the authors, who take full responsibility. S.N. gratefully acknowledges support by Anthropic and the use of \texttt{Claude Science}.

The authors also acknowledge use of the \texttt{Ricci} and \texttt{RGTC} packages for tensor calculations for \texttt{Mathematica}, and acknowledge support from the research project PID2024-159420NB-C43, and the Proyecto de Investigaci\'on SAFE25003 from the Consejo Superior de Investigaciones Cient\'ificas (CSIC).
G.G.C acknowledges support by the Spanish Ministry of Science, Innovation and
Universities under the FPU predoctoral grant FPU25/05733.
This publication has been funded within the framework of the R\&D\&I Project CEX2025-001574-S, funded by MICIU/AEI/10.13039/501100011033. The research presented in this publication falls within the research line Origin and Composition of the Universe: Astroparticles and Cosmology (Astro/Cosmo).

\appendix
\section{Computation of $\calF$ modes \label{app:A}}

Starting from the definition of $\calF$ in Eq.~\ref{eq:def_Fmunu_and_calF}
 and Eq.~\eqref{eq:fexpansion} we write

\begin{align}
    \calF &= -\frac14 F_{\mu \nu} F^{\mu \nu}\nonumber\\&= -\frac14 \cdot \frac12(\ff_{\mu \nu}e^{i \theta / \varepsilon} + \ff^*_{\mu \nu}e^{-i \theta / \varepsilon})\cdot \frac12(\ff^{\mu \nu} e^{i\theta/\varepsilon} + \ff^{* \mu \nu} e^{-i \theta /\varepsilon})\nonumber \\ 
    &= -\frac1{16} (2\ff^*_{\mu \nu}\ff^{\mu \nu} + \ff_{\mu \nu} \ff^{\mu \nu}e^{2i \theta/\varepsilon} + \ff^*_{\mu \nu} \ff^{* \mu \nu} e^{-2 i\theta/\varepsilon}).
\end{align} 

Finally by analogy with Eq.~\eqref{eq:Fharm} we can read the form of the modes
in Eq.~\eqref{eq:FavFtt}.

\section{Transported area law \label{app:B}}

To prove why the area follows the transport law

\begin{equation}\label{eq:area_transport}
    A^{-1} \frac{d A}{d\lambda} = \nabla_\mu k^\mu,
\end{equation}

we start by defining the rays with an initial point and the parameter 
$\lambda$, $x^\mu (\lambda, y^a)$, defined so that

\begin{equation}
    k^\mu = \partial_\lambda x^\mu, \;\; \; \; e^\mu_a = \frac{\partial x^\mu}{\partial y^a},
\end{equation}

where $e^\mu_a$ are the projectors onto the constant $\theta$ spheres. Then
we make use of these to define the projected metric and the area by

\begin{equation}
    q_{ab} = e^\mu_a e^\nu_b g_{\mu \nu}, \;\;\;\; A = \sqrt{q} = \sqrt{det(q_{ab})}.
\end{equation}

Therefore the variation of the area with $\lambda$ can be obtained in terms
of the variation of the projected metric via the Jacobi equation

\begin{equation}
    \frac{d A}{d\lambda} = \frac1{2 \sqrt{q}} \frac{dq}{d \lambda} = \frac{q}{2\sqrt{q}}q^{a b} \frac{d q_{a b}}{d \lambda} = \frac{A}{2} q^{ab} \frac{d q_{a b}}{d \lambda}.
\end{equation}

Now to compute the variation of the metric along the flow defined by k we 
make use of the lie derivative

\begin{equation}
    \frac{d q_{a b}}{d\lambda} = L_k q_{a b} = 2 \nabla_{(a} k_{b)},
\end{equation}
which leads to
\begin{equation}
    A^{-1} \frac{d A}{d\lambda} = q^{a b} \nabla_a k_b = q^{\mu \nu} \nabla_\mu k_\nu,
\end{equation}
where $q^{\mu \nu}$ is defined as $q^{\mu \nu} = q^{a b} e^\mu_a e^\nu_b$.

Finally, we can use the second null vector, $l^\mu$, defined in Eq.~\eqref{eq:def_l} to obtain the projector onto the screen, $P^\mu{}_\nu$, defined as $P^\mu{}_\nu = \delta^\mu_\nu + k^{\mu} l_{\nu} + l^{\mu} k_{\nu}$. And with it obtain an explicit version of the projected metric.

\begin{equation}
    q^{\mu \nu} = P^\mu{}_\alpha P^\nu{}_\beta g^{\alpha \beta} = g^{\mu \nu} + 2 k^{(\mu} l^{\nu)}. 
\end{equation}

Using this, and the fact that $k^\mu \nabla_\mu k_\nu = k^\mu \nabla_\nu k_\mu$
we can see that

\begin{equation}
    q^{\mu \nu}\nabla_\mu k_\nu = g^{\mu \nu}\nabla_\mu k_\nu = \nabla_\mu k^\mu,
\end{equation}
thus proving the form in Eq.~\eqref{eq:area_transport}.

\bibliographystyle{apsrev4-1}
\bibliography{references}
\end{document}